\documentclass[11pt]{article}

\usepackage[preprint]{acl}

\usepackage{times}
\usepackage{latexsym}

\usepackage[T1]{fontenc}

\usepackage[utf8]{inputenc}

\usepackage{microtype}

\usepackage{inconsolata}

\usepackage{graphicx}

\usepackage{booktabs}
\usepackage{wrapfig}
\usepackage{graphicx}
\usepackage{colortbl}
\usepackage{amsmath}
\usepackage{amssymb}
\usepackage{xcolor}
\usepackage{multirow}
\definecolor{groupgray}{gray}{0.94}

\usepackage{tcolorbox}
\ifcsname promptbox\endcsname
\else
\newtcolorbox{promptbox}[1]{
  title={#1},
  colback=white,
  colbacktitle=black!5,
  colframe=black!45,
  coltitle=black,
  fonttitle=\normalfont\small\bfseries,
  fontupper=\normalfont\small,
  boxrule=0.4pt,
  arc=1mm,
  left=6pt,right=6pt,top=5pt,bottom=5pt,
  before skip=5pt,after skip=5pt,
  before upper={\setlength{\parindent}{0pt}\setlength{\parskip}{3pt}}
}
\fi
\tcbuselibrary{raster}
\usepackage{tabularx}

\newtcolorbox{cbodisplaybox}[1]{
  title={#1},
  colback=white,
  colbacktitle=black!5,
  colframe=black!45,
  coltitle=black,
  fonttitle=\normalfont\small\bfseries,
  fontupper=\normalfont\small,
  fontlower=\normalfont\small,
  boxrule=0.4pt,
  after skip=0pt,
  arc=1mm,
  left=6pt,right=6pt,top=5pt,bottom=5pt,
  before upper={\raggedright\setlength{\parindent}{0pt}\setlength{\parskip}{0pt}},
  before lower={\raggedright\setlength{\parindent}{0pt}\setlength{\parskip}{0pt}}
}

\title{Cascade-Balanced Optimization: Learning to Interact with Rules for E-commerce Relevance Modeling}

\author{
  \textbf{Xizi Luo\textsuperscript{1,2$\dagger$}},
  \textbf{Xiangjiang Tang\textsuperscript{2,3$\dagger$}},
  \textbf{Yifan Ma\textsuperscript{2}},
  \textbf{Li Huang\textsuperscript{2}},
  \textbf{Weida Zhu\textsuperscript{2}},\\
  \textbf{Renqian Zhang\textsuperscript{1*}},
  \textbf{Zian Zhai\textsuperscript{2,4$\dagger$}}
  \\
  \textsuperscript{1}School of Economics and Management, Beihang University, Beijing, China
  \\
  \textsuperscript{2}Shanghai Dewu Information Group Co., Ltd., Shanghai, China
  \\
  \textsuperscript{3}Global College, Shanghai Jiao Tong University, Shanghai, China
  \\
  \textsuperscript{4}School of Computer Science and Engineering, UNSW Sydney, Australia
  \\
  \small{
  \textbf{Correspondence:}
  \href{mailto:zhangrenqian@buaa.edu.cn}{zhangrenqian@buaa.edu.cn}
}
}

\begin{document}
\maketitle
\renewcommand{\thefootnote}{\fnsymbol{footnote}}
\footnotetext[1]{Corresponding author.}
\footnotetext[2]{Work done while the authors were interns at Dewu.} 
\begin{abstract}
E-commerce search relevance often depends on fine-grained domain rules, yet existing large language model approaches typically determine rule use through prompting, external retrieval, or reward design. We introduce a learned rule interaction mechanism in which the model selects applicable rules for each query--item pair from a compact index, and the environment returns their full texts for subsequent reasoning and staged decisions. The resulting structured trajectories vary substantially in both component length and decision depth, causing standard token-level objectives to implicitly couple optimization weight with token count and trajectory depth. To address this issue, we propose Cascade-Balanced Optimization (CBO), which hierarchically normalizes objectives across semantic units and active decision stages. We instantiate CBO for both supervised fine-tuning and group relative policy optimization. On an industrial benchmark containing 60K query--item pairs, our method achieves 85.83\% accuracy and 83.77\% Macro-F1, outperforming the strongest structured reinforcement learning baseline by 1.24 and 1.53 points, respectively. Ablations support the contributions of learned rule interaction, cascade-balanced aggregation, and dynamic sampling.
\end{abstract}

\section{Introduction}
Query--item (QI) relevance is a fundamental component of e-commerce search, determining whether retrieved and ranked items satisfy users' search intent~\citep{lin2024deep}. In practice, QI relevance depends on how the query and item match across multiple dimensions, rather than on overall semantic similarity alone~\citep{shen2026requirement}. Different types of mismatch can lead to different relevance levels: some make a QI partially relevant, whereas others make it irrelevant. These judgments are particularly challenging for brand and category
mismatches and for long-tail queries. In industrial annotation practice, these boundaries are often codified into explicit relevance guidelines and rules~\citep{lu2026rair}.

Large language models (LLMs) have enabled richer supervision for e-commerce relevance beyond relevance labels alone. Recent methods combine chain-of-thought (CoT) supervision and reinforcement learning (RL), while incorporating explicit relevance rules through data construction, retrieval, or reward design
~\citep{tang2025lref,dong2026taosr1,yang2026taosr}. In these approaches, rule use is externally specified. We instead ask: Can the model itself select the rules applicable to each QI and then make subsequent judgments based on the rule text returned by the environment?

\begin{figure*}[t]
    \centering
    \includegraphics[width=\textwidth]{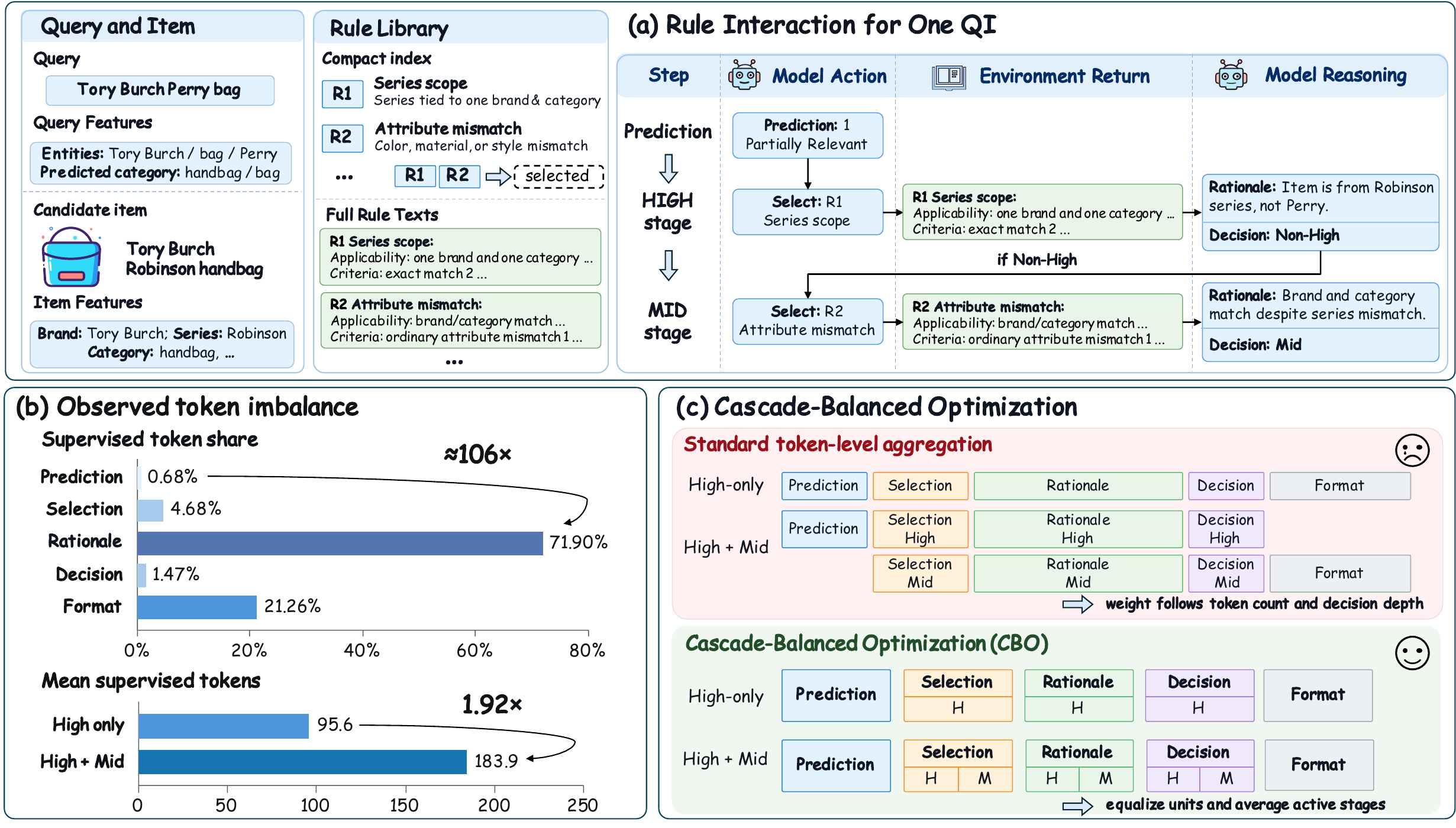}
    \caption{Overview of learned rule interaction and Cascade-Balanced Optimization.
(a) Illustrative rule interaction with abbreviated rule texts.
(b) Supervised-token statistics over 150K SFT trajectories.
(c) Standard token-level aggregation versus CBO.
Returned rule tokens are excluded from the training objective.}
    \label{fig:intro}
\end{figure*}

To this end, we treat rule selection itself as a decision that the model must learn. We organize long-standing relevance annotation guidelines into a reusable rule library. Each rule contains detailed applicability conditions and decision criteria, making it inefficient to expose the full library for every QI. The model instead observes a compact rule index and selects the rules applicable to the current QI. The environment returns the selected rule texts, which condition subsequent reasoning and intermediate decisions (Figure~\ref{fig:intro}(a)). To structure the three relevance levels, we adopt the two-stage ordinal decomposition used in prior cascaded relevance modeling~\citep{jin2026core}. The resulting supervision forms a structured trajectory of rule selection, reasoning, and intermediate decisions, with different QIs traversing different numbers of decision stages.

This structured supervision creates an optimization mismatch with standard token-level objectives. Rule selection, reasoning, and intermediate decisions serve different roles, yet vary substantially in length, while deeper trajectories contain additional decision stages. Standard supervised fine-tuning (SFT) aggregates loss over all trainable tokens, so longer parts receive greater total weight. In RL, token-level aggregation likewise assigns greater nominal weight to longer spans, even when components receive separate
advantages. Standard aggregation therefore implicitly turns generation length and decision depth into optimization weight, although neither is an explicit measure of importance for relevance judgment. 

To address this mismatch (Figure~\ref{fig:intro}(b,c)), we propose Cascade-Balanced Optimization (CBO), which normalizes aggregation weights across semantic units and their active decision stages. We instantiate CBO for SFT and group relative policy optimization (GRPO), yielding CB-SFT and CB-GRPO, respectively. During RL, the final prediction and intermediate decisions receive separate correctness signals, allowing policy updates to distinguish errors arising at different decision stages. We further use their reward variation to prioritize informative rollout groups during RL.

We evaluate our approach on an industrial e-commerce relevance benchmark containing 60K QIs, annotated by a dedicated team of over 20 annotators. Our full method achieves 85.83\% accuracy (ACC) and 83.77\% Macro-F1, improving over Label-only SFT by 1.80 and 1.83 points, respectively, and over the strongest structured RL baseline by 1.24 and 1.53 points. Gains over Label-only SFT are larger on the Hard subset,
reaching 4.16/4.52 points. Controlled ablations further support the contributions of cascade-balanced aggregation, rule interaction, and dynamic sampling.

Our main contributions are summarized as follows. (1) We introduce a training-time rule interaction mechanism that lets the model select applicable relevance rules and make judgments using rule text returned by the environment. (2) We propose CBO, which applies a unified aggregation principle to SFT and GRPO to prevent token count and decision depth from solely determining optimization weight. (3) We provide a systematic evaluation of CB-SFT and CB-GRPO on an industrial relevance benchmark, with controlled ablations showing that both cascade-balanced optimization and learned rule interaction contribute to the performance gains.

\section{Related Work}
\label{sec:related-work}

\textbf{LLMs for E-commerce Relevance.} Research on e-commerce search relevance addresses efficient discriminative query--item matching while also exploring LLM-based generative judgments and structured supervision for fine-grained relevance modeling.
DeepBoW uses sparse word-weight representations for efficient and interpretable matching~\citep{lin2024deep}, whereas DaRL improves LLM-based relevance modeling by addressing fine-grained relevance discrimination and distribution shifts~\citep{liu2024boosting}.
Beyond supervision on final labels alone, LLM-based relevance methods use intermediate judgments and rationales to provide structured training signals.
ELLM and Rationale-Guided Distillation exploit rationale-based supervision or distillation~\citep{zhao2025Explainable,agrawal2025rationale}, while LREF, TaoSR1, and LoRE further combine structured reasoning supervision with preference optimization or RL~\citep{tang2025lref,dong2026taosr1,lu2026lore}.
CORE decomposes ordinal relevance prediction into cascaded decisions and trains with stage-level correctness signals derived from relevance labels~\citep{jin2026core}; we adopt this ordinal decomposition.

\textbf{Rule-Guided Relevance and External Knowledge.} Existing methods introduce domain rules at different stages: LREF incorporates relevance rules into CoT construction~\citep{tang2025lref}; TaoSR1 retrieves applicable rules based on externally annotated atomic factors~\citep{dong2026taosr1}; ADORE uses rule-aware relevance discrimination to construct domain-specific training data~\citep{fang2025adore}; and TaoSR-AGRL incorporates relevance criteria into structured rewards~\citep{yang2026taosr}.
Regarding external knowledge utilization, K-CARE uses behavioral information and expert-curated prototypes to support relevance judgments~\citep{chen2026kcare}, while DyKnow-RAG learns to leverage retrieved context or limit its influence~\citep{xu2026learning}.
In the rule-guided methods above, rule use is specified through prompting, external retrieval signals, data construction, or reward design. In contrast, we make the identification of applicable rules itself a learned model decision.

\textbf{Credit Assignment and Loss Aggregation.} Structured post-training involves two related but distinct questions: how to construct feedback for intermediate decisions and how to distribute optimization weight across trajectory components. Process supervision provides finer-grained feedback for intermediate reasoning steps, including progress-based rewards and implicit process rewards derived from response-level supervision~\citep{setlur2025rewarding,yuan2025free}. For multi-step agent trajectories, GiGPO combines episode-level advantages with step-group advantages computed at shared environment states to provide hierarchical credit assignment~\citep{feng2025groupingroup}. However, finer-grained step feedback does not by itself control the aggregation weights assigned to semantic units and their active decision stages. Regarding objective aggregation, DAPO adopts token-level policy loss aggregation across responses~\citep{yu2025dapo}, while Dr.~GRPO analyzes biases induced by response-length and reward-variance normalization~\citep{liu2025understanding}. ConfPO, Critical Tokens Matter, and Token Hidden Reward reweight token-level learning signals using confidence, contrastive signals, or estimated token influence~\citep{yoon2025confpo,lin2025critical,deng2026token}. ResT partitions tool-use trajectories into semantic regions and reshapes token-level policy gradients using region-level entropy and a curriculum mechanism~\citep{lin2026rest}. These methods primarily adjust optimization weights using training statistics or estimates of token influence, whereas CBO targets structural imbalance caused by semantic-unit length and the number of active decision stages, applying the same hierarchical normalization principle to both SFT and GRPO.

\section{Preliminaries}
\subsection{Ordinal Relevance Formulation}
\label{sec:ordinal-relevance}

We formulate e-commerce search relevance as a three-level classification task. Given a query and a candidate item, let $x$ denote their input representation, including their available structured features. The input additionally includes a small set of general relevance guidelines shared across all samples. Each QI is associated with a relevance label $y\in\{0,1,2\}$, where $0$, $1$, and $2$ denote irrelevant, partially relevant, and fully relevant, respectively.

We use the two-stage ordinal decomposition adopted in prior cascaded relevance modeling~\citep{jin2026core}. The High decision separates $y=2$ from $y\in\{0,1\}$:
\begin{equation}
h^*(y)=
\begin{cases}
\mathrm{High}, & y=2,\\
\mathrm{Non\text{-}High}, & y\in\{0,1\}.
\end{cases}
\end{equation}

If the High decision is $\mathrm{Non\text{-}High}$, the Mid decision further separates $y=1$ from $y=0$:
\begin{equation}
m^*(y)=
\begin{cases}
\mathrm{Mid}, & y=1,\\
\mathrm{Low}, & y=0,
\end{cases}
\qquad y\in\{0,1\}.
\end{equation}

\subsection{Rule Interaction and Structured Trajectory}
\label{sec:structured-reasoning}

We train on structured trajectories combining rule selection, CoT rationales, and ordinal decisions. Let $\mathcal K$ denote the fine-grained relevance rule library. The model observes a compact index containing rule identifiers and brief descriptions. At each active decision stage $b\in\{H,M\}$, the model selects zero to two rules $S_b$. The environment returns their full texts $E_b$, after which the model generates a rationale $R_b$ and decision $D_b$.

Recent work on search relevance reports gains in accuracy and inference efficiency from placing the relevance prediction before reasoning~\citep{dong2026taosr1,zhang2026answer}.
We adopt this output order: the prediction $P$ precedes rule interaction during training, and generation stops after $P$ at evaluation. Let $\tau_b=(S_b,E_b,R_b,D_b)$ denote the interaction at stage $b\in\{H,M\}$. The serialized training trajectory is $\tau=(P;\tau_H;[\tau_M])$, where the Mid block is present only when $D_H=\mathrm{Non\text{-}High}$. Since $E_H$ and $E_M$ are environment-provided, their tokens are masked from the training objective.

We partition the trainable tokens into five semantic units $\mathcal U=\{P,S,R,D,F\}$, denoting prediction, rule selection, rationale, decision, and response-format tokens, respectively. For $S$, $R$, and $D$, each unit contains its High and optional Mid components.

\subsection{Standard Training Objectives}
\label{sec:training-objectives}

\textbf{Supervised Fine-Tuning.}
Let $T_i$ denote the trainable token positions in trajectory $i$, and let $\ell_{i,t}$ denote the standard autoregressive loss of token $t$. For a training batch $\mathcal B$, conventional SFT averages over all trainable tokens:
\begin{equation}
\mathcal L_{\mathrm{SFT}}^{\mathrm{token}}
=
\frac{
\displaystyle
\sum_{i\in\mathcal B}
\sum_{t\in T_i}
\ell_{i,t}
}{
\displaystyle
\sum_{i\in\mathcal B}|T_i|
}.
\label{eq:standard-sft}
\end{equation}

\textbf{Group Relative Policy Optimization.}
GRPO~\citep{shao2024deepseekmath} samples $G$ responses per input. Let $o_i$ denote a sampled response to input $x_i$. Under outcome supervision, it receives reward $r_i$ and advantage $A_i=(r_i-\mu_r)/(\sigma_r+\epsilon)$, where $\mu_r$ and $\sigma_r$ are the mean and standard deviation of rewards within its input group. The advantage is shared by all trainable tokens in the response.

We adopt token-level rather than sequence-level aggregation~\citep{yu2025dapo,zeng2026balanced}.
Let
$\rho_{i,t}=
\pi_\theta(o_{i,t}\mid x_i,o_{i,<t})/
\pi_{\theta_{\mathrm{old}}}(o_{i,t}\mid x_i,o_{i,<t})$
denote the importance ratio, and
$\bar\rho_{i,t}=
\operatorname{clip}(\rho_{i,t},1-\epsilon_c,1+\epsilon_c)$.
For structured trajectories, the prefix also includes rule texts returned before token $t$. We write
$\mathbb E_{i,t}[f_{i,t}]
=N^{-1}\sum_i\sum_{t\in T_i}f_{i,t}$,
where $i$ ranges over responses in the mini-batch, $T_i$ contains trainable token positions, and $N=\sum_i|T_i|$. The objective is
\begin{equation}
\mathcal J_{\mathrm{GRPO}}^{\mathrm{token}}(\theta)
=
\mathbb E_{i,t}\!\left[
\min(\rho_{i,t}A_i,\bar\rho_{i,t}A_i)
-\beta D_{\mathrm{KL}}^{i,t}
\right].
\label{eq:grpo-token}
\end{equation}

Here, $D_{\mathrm{KL}}^{i,t}$ is the token-level KL penalty against a reference policy, with coefficient $\beta$.

\section{Methodology}
\begin{figure*}[t]
    \centering
    \includegraphics[width=\linewidth]{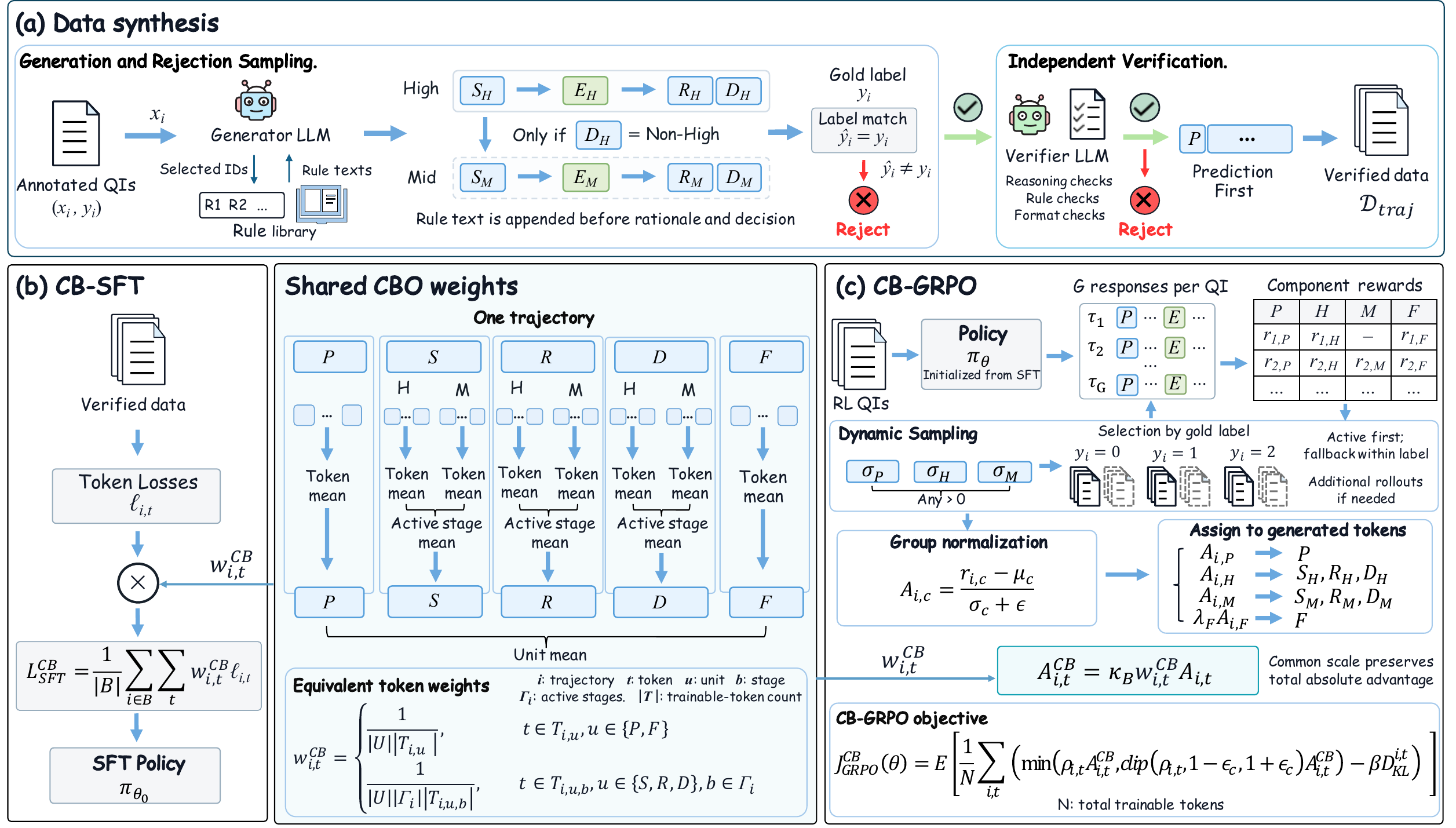}
\caption{Overview of our training pipeline.
(a) Rule interaction, rejection sampling, and independent verification produce structured trajectories, serialized with the prediction first.
(b) CB-SFT averages token losses within each semantic unit, balancing its active stages where applicable, then averages across units.
(c) CB-GRPO applies the shared structural weights to token advantages and selects whole QI groups using variation in valid prediction, High, or Mid rewards.
Returned rule texts provide context but are excluded from the training objectives.}
    \label{fig:method}
\end{figure*}

Figure~\ref{fig:method} summarizes our training pipeline, which combines structured reasoning data synthesis with CBO for SFT and GRPO.

\subsection{Structured Reasoning Data Synthesis}
\label{sec:data-synthesis}

\textbf{Generation and Rejection Sampling.} Starting from human-annotated QIs $(x_i,y_i)$, a generator LLM synthesizes structured trajectories through the rule interaction defined in Section~\ref{sec:structured-reasoning} (Figure~\ref{fig:method}(a)). It first executes the interaction at the High stage and proceeds to the Mid stage only when the High decision is \emph{Non-High}. The resulting High and, when applicable, Mid decisions determine a candidate relevance label $\hat y_i$ according to Section~\ref{sec:ordinal-relevance}. We retain a generated response only when $\hat y_i=y_i$. The gold label is used for rejection sampling and is not provided to the generator.

\textbf{Independent Verification.} Matching the target label does not guarantee that the generated reasoning is valid. We therefore use a separate verifier LLM to check whether the selected rules are applicable and whether the generated rationales and High/Mid decisions are supported by the QI input and returned rule texts. Deterministic checks additionally validate the output format, rule identifiers, rule-text consistency, and the cascaded decision path. Only samples that pass both the verifier LLM and deterministic checks are retained for training. We denote the retained dataset by $\mathcal D_{\mathrm{traj}}$. Abridged generation and verification prompts are provided in Appendix~\ref{app:prompt-templates} (Figure~\ref{fig:prompt-generation}).

For each accepted sample, the derived label $\hat y_i$ is serialized as the leading prediction $P_i$ to match Section~\ref{sec:structured-reasoning}. This serialization changes only the output order; the rule selections, rationales, and High/Mid decisions are not regenerated.

\subsection{Cascade-Balanced SFT}
\label{sec:cb-sft}

We first instantiate CBO for supervised fine-tuning, yielding Cascade-Balanced SFT. Unlike sequence normalization, which only equalizes total trajectory weights, CB-SFT additionally balances semantic units and active stages. Let $\Gamma_i\in\{\{H\},\{H,M\}\}$ denote the active decision stages of trajectory $i$. Let $T_{i,u}\subseteq T_i$ denote the trainable tokens belonging to unit $u$. For $u\in\{S,R,D\}$, let $T_{i,u,b}\subseteq T_{i,u}$ denote its tokens at stage $b\in\Gamma_i$.

Figure~\ref{fig:method}(b) illustrates the hierarchy: token means within components, active stage means for $S$, $R$, and $D$, and a mean across semantic units. For each trainable token $t$, let $u$ denote its semantic unit and, for $u\in\{S,R,D\}$, let $b$ denote its decision stage. We assign the following structural weights:
\begin{equation}
\begin{aligned}
w_{i,t}^{\mathrm{CB}}
&=
\frac{1}{|\mathcal U|\,|T_{i,u}|},
&& u\in\{P,F\},
\\[1mm]
w_{i,t}^{\mathrm{CB}}
&=
\frac{1}
{|\mathcal U|\,|\Gamma_i|\,|T_{i,u,b}|},
&& u\in\{S,R,D\},\ b\in\Gamma_i .
\end{aligned}
\label{eq:cb-weight}
\end{equation}

CB-SFT then applies these structural weights to the token losses:
\begin{equation}
\mathcal L_{\mathrm{SFT}}^{\mathrm{CB}}
=
\frac{1}{|\mathcal B|}
\sum_{i\in\mathcal B}
\sum_{t\in T_i}
w_{i,t}^{\mathrm{CB}}\,\ell_{i,t}.
\label{eq:cb-sft}
\end{equation}

By construction, each semantic unit receives total weight $1/|\mathcal U|$; for $S$, $R$, and $D$, this weight is shared equally across the active High/Mid stages.

\subsection{Cascade-Balanced GRPO}
\label{sec:cb-rl}

Starting from the CB-SFT policy, CB-GRPO applies the same structural weights during RL (Figure~\ref{fig:method}(c)).

\textbf{Reward and Advantage.}
GRPO samples $G$ structured trajectories per input. Let $\hat\tau_i$ denote a sampled trajectory for input $x_i$ with gold label $y_i$, generated prediction $\hat P_i$, and stage decisions $\hat D_{i,b}$. Following prior cascaded relevance optimization~\citep{jin2026core}, we use separate deterministic rewards for the prediction, High, Mid, and format components. Using the targets defined in Section~\ref{sec:ordinal-relevance}, prediction and High rewards are $r_{i,P}=\mathbb I[\hat P_i=y_i]$ and $r_{i,H}=\mathbb I[\hat D_{i,H}=h^*(y_i)]$. For $y_i\in\{0,1\}$, the Mid reward $r_{i,M}=\mathbb I[\hat D_{i,M}=m^*(y_i)]$ is evaluated only when High is correct and Mid is reached. The format reward is $r_{i,F}=\mathbb I[\mathrm{fmt}(\hat\tau_i)]$, where $\mathrm{fmt}$ checks the required output format.

For each reward type $c\in\{P,H,M,F\}$, we apply the group
normalization defined in Section~\ref{sec:training-objectives}
within each input group over responses with valid rewards, yielding $A_{i,c}$. Invalid components receive zero advantage. If fewer than two valid responses are available or their rewards have zero variance, all advantages for that reward type within the group are set to zero. The prediction receives $A_{i,P}$; the High and Mid components of $S$, $R$, and $D$ receive $A_{i,H}$ and $A_{i,M}$, respectively; and format tokens receive $\lambda_F A_{i,F}$. Here, $\lambda_F$ controls the contribution of format advantages. RL uses only the deterministic rewards above; the verifier is used only during data synthesis. Validity masks and incomplete
trajectories are detailed in Appendix~\ref{app:reward-details}.

\textbf{Cascade-Balanced Aggregation.}
The component advantages determine which generated spans are reinforced, while the shared CBO weights in Eq.~\eqref{eq:cb-weight} control their relative structural contributions. Let $A_{i,t}$ denote the component advantage routed to trainable token $t$. We define the effective token advantage as
\begin{equation}
A_{i,t}^{\mathrm{CB}}
=
\kappa_{\mathcal B}
w_{i,t}^{\mathrm{CB}}
A_{i,t}.
\label{eq:cb-effective-adv}
\end{equation}
The common scale is computed over the selected rollout batch
$\mathcal B$:
\begin{equation}
\kappa_{\mathcal B}
=
\frac{\sum_{i\in\mathcal B}\sum_{t\in T_i}|A_{i,t}|}
{\sum_{i\in\mathcal B}\sum_{t\in T_i}
 |w_{i,t}^{\mathrm{CB}}A_{i,t}|}.
\label{eq:cb-scale}
\end{equation}
For nondegenerate batches, this preserves the total absolute advantage magnitude. The scale is fixed during policy updates; we use $\kappa_{\mathcal B}=1$ when either sum is at most $10^{-6}$ to avoid unstable rescaling. CB-GRPO substitutes $A_{i,t}^{\mathrm{CB}}$ for $A_i$ in the clipped policy term of Eq.~\eqref{eq:grpo-token}, leaving the KL penalty unchanged.

\textbf{Dynamic Sampling.}
Dynamic sampling has been used to prioritize rollout groups with nonzero reward variation~\citep{yu2025dapo}. In our cascaded setting, prediction correctness alone may overlook useful variation in the High and Mid decisions. Different relevance errors can receive the same zero prediction reward. For example, when $y_i=1$, one trajectory may predict $2$ and decide High, while another predicts $0$ and decides Non-High followed by Low. Both receive zero prediction reward, but their High rewards differ. For each component, we compute the reward variance over its valid responses when at least two are available. We prioritize a group if
\begin{equation}
\mathbb I\!\left[
\exists c\in\{P,H,M\}:
\mathrm{Var}(r_c)>0
\right]
=1.
\label{eq:active-group}
\end{equation}
We select whole QI groups within each gold label, prioritizing active groups and filling any shortfall with inactive groups of the same label (Appendix~\ref{app:dynamic-sampling}).

\section{Experiments}
\label{sec:experiments}

We evaluate whether our framework improves relevance classification over label-only supervision and structured training baselines. We then examine the contributions of semantic unit balancing and active stage averaging in CBO, as well as rule interaction and dynamic sampling.

\subsection{Experimental Setup}
\label{sec:experimental-setup}

\textbf{Datasets.}
We construct the training sets from human-annotated QI pairs with relevance labels $y\in\{0,1,2\}$. Following Section~\ref{sec:data-synthesis}, we use Qwen3.7-Max~\citep{qwen37} for generation and DeepSeek-V4-Flash~\citep{deepseekai2026deepseekv4highlyefficientmilliontoken} for verification, yielding 150K verified structured trajectories for SFT. For RL, we screen additional QIs using a frozen CB-SFT checkpoint and retain candidates whose valid sampled trajectories include both correct and incorrect final predictions~\citep{gao2026divagrpo}. We select 30K QIs from these candidates, with 10K per class. The SFT and RL sets contain disjoint QI pairs.

\begin{table}[t]
\centering
\small
\begin{tabular}{lrrrr}
\toprule
Subset & QI & \#0 & \#1 & \#2 \\
\midrule
General & 20K & 6,667 & 6,667 & 6,666 \\
Online  & 20K & 1,094 & 2,912 & 15,994 \\
Hard    & 20K & 6,000 & 4,000 & 10,000 \\
\midrule
Overall & 60K & 13,761 & 13,579 & 32,660 \\
\bottomrule
\end{tabular}
\caption{Label distributions of the evaluation subsets. Each subset contains 20K QIs; Overall pools all three.}
\label{tab:benchmark-statistics}
\end{table}

\begin{table*}[t]
\centering
\scriptsize
\setlength{\tabcolsep}{2.1pt}
\renewcommand{\arraystretch}{1.04}

\resizebox{\textwidth}{!}{%
\begin{tabular}{l cc cc cc cc ccc}
\toprule
&
\multicolumn{2}{c}{General} &
\multicolumn{2}{c}{Online} &
\multicolumn{2}{c}{Hard} &
\multicolumn{2}{c}{Overall} &
\multicolumn{3}{c}{Class-wise F1} \\
\cmidrule(lr){2-3}
\cmidrule(lr){4-5}
\cmidrule(lr){6-7}
\cmidrule(lr){8-9}
\cmidrule(lr){10-12}

Method
& ACC & Macro-F1
& ACC & Macro-F1
& ACC & Macro-F1
& ACC & Macro-F1
& $\mathrm{F1}_0$ & $\mathrm{F1}_1$ & $\mathrm{F1}_2$ \\
\midrule

\rowcolor[gray]{0.96}
\multicolumn{12}{l}{\textbf{General LLMs}} \\

DeepSeek-V4-Pro
& 60.88 & 57.58
& 69.70 & 45.54
& 51.05 & 47.26
& 60.54 & 53.63
& 59.05 & 26.92 & 74.91 \\

\rowcolor[gray]{0.96}
\multicolumn{12}{l}{\textbf{Direct Classification}} \\

Label-only SFT
& \underline{87.41} & \underline{87.42}
& \underline{90.83} & \underline{78.91}
& 73.84 & 71.38
& 84.03 & 81.94
& \underline{80.10} & 77.07 & 88.64 \\

\rowcolor[gray]{0.96}
\multicolumn{12}{l}{\textbf{Structured SFT}} \\

Token-level SFT
& 82.00 & 82.01
& 83.27 & 63.47
& 67.24 & 64.71
& 77.50 & 74.76
& 73.67 & 66.33 & 84.29 \\

Sequence-level SFT
& 81.86 & 81.80
& 84.43 & 63.82
& 68.04 & 64.61
& 78.11 & 74.89
& 73.51 & 66.01 & 85.14 \\

CB-SFT
& 85.97 & 85.99
& 86.95 & 71.50
& 71.54 & 69.42
& 81.48 & 79.22
& 77.24 & 73.53 & 86.90 \\

\rowcolor[gray]{0.96}
\multicolumn{12}{l}{\textbf{Structured RL}} \\

GRPO
& 86.86 & 86.87
& 90.27 & 76.87
& 76.11 & 73.64
& 84.41 & 82.02
& 79.48 & 77.07 & 89.52 \\

StepGRPO
& 87.00 & 87.01
& 90.38 & 77.08
& \underline{76.40} & \underline{74.01}
& \underline{84.59} & \underline{82.24}
& 79.68 & \underline{77.43} & \underline{89.62} \\

\textbf{CB-GRPO (Ours)}
& \textbf{88.00} & \textbf{88.01}
& \textbf{91.50} & \textbf{79.79}
& \textbf{78.00} & \textbf{75.90}
& \textbf{85.83} & \textbf{83.77}
& \textbf{81.10} & \textbf{79.93} & \textbf{90.29} \\

\bottomrule
\end{tabular}%
}
\caption{
Main results on the evaluation benchmark. ACC and Macro-F1 (\%) are reported for each subset and Overall; class-wise F1 is reported on Overall. Best results are in \textbf{bold} and second-best results are underlined.}
\label{tab:main-results}
\end{table*}

Our evaluation comprises three subsets: General, Online, and Hard (Table~\ref{tab:benchmark-statistics}). \emph{General} covers common, relatively frequent queries with an approximately balanced label distribution.
\emph{Online} follows the label distribution of real search traffic, where fully relevant QIs dominate.
\emph{Hard} focuses on challenging cases involving brand mismatches, category mismatches, and long-tail queries. The three subsets share no exact QIs with one another or with the training data.

\textbf{Compared Methods.}
We compare our approach with general LLMs, direct relevance classification methods, and structured SFT and RL baselines.
\emph{DeepSeek-V4-Pro}~\citep{deepseekai2026deepseekv4highlyefficientmilliontoken} directly predicts relevance labels without domain training.
\emph{Label-only SFT} is trained on the same 180K QIs used by our full pipeline but generates only the relevance label.
For structured SFT, \emph{Token-level SFT} averages the loss over all trainable tokens in a batch, while \emph{Sequence-level SFT} first averages token losses within each trajectory and then across trajectories~\citep{hu2025openrlhf,nvidia2026nemotron3super}.
\emph{CB-SFT} uses the objective in Section~\ref{sec:cb-sft}.
All three use the same 150K QIs and target trajectories. For the main RL comparison, all methods start from the same CB-SFT checkpoint and use the same 30K QIs.
\emph{GRPO}~\citep{shao2024deepseekmath} uses prediction correctness and a format reward with token-level aggregation~\citep{yu2025dapo}.
\emph{StepGRPO} uses component advantages~\citep{jin2026core} with the same aggregation.
\emph{CB-GRPO} further applies the cascade-balanced aggregation and dynamic sampling in Section~\ref{sec:cb-rl}.

\textbf{Evaluation Metrics.} We report accuracy (ACC) and Macro-F1 on each subset and on their pooled union (Overall). Macro-F1 gives equal weight to the F1 scores of the three relevance classes, complementing ACC under the skewed label distribution of the Online subset. We additionally report $\mathrm{F1}_0$, $\mathrm{F1}_1$, and $\mathrm{F1}_2$ on Overall to examine performance across relevance levels. All metrics evaluate relevance classification at the QI level.

\textbf{Implementation Details.}
All task-specific models use
Qwen3-4B-Instruct-2507~\citep{yang2025qwen3} and are fine-tuned with LoRA~\citep{hu2022lora} using rank 64 and $\alpha=128$. SFT is trained for one epoch with an effective batch size of 64 and a learning rate of $2\times10^{-5}$. RL is implemented with verl~\citep{sheng2025Hybrid}, using 128 QIs per rollout batch, $G=6$ rollouts per QI, and a learning rate of $5\times10^{-7}$. All RL methods are trained for one epoch on the 30K RL set. Each SFT and RL run uses 4 NVIDIA H20 GPUs. We evaluate structured models with greedy decoding, stopping after the leading prediction block. Data selection, training, and sampling details are provided in Appendix~\ref{sec:training-details}; abridged prompts appear in Appendix~\ref{app:prompt-templates}.

\subsection{Main Results}
\label{sec:main-results}

\textbf{Overall Performance.}
Table~\ref{tab:main-results} shows that CB-GRPO achieves the highest ACC and Macro-F1 among the compared methods on all three subsets and Overall. Compared with Label-only SFT, which uses the same 180K training QIs, it improves Overall ACC/Macro-F1 by 1.80/1.83 points, with the largest gains on Hard
(4.16/4.52 points). DeepSeek-V4-Pro trails the fine-tuned models, suggesting a benefit from domain-specific training in this setting.

\textbf{Structured SFT and RL.} Among structured SFT methods, CB-SFT achieves the best Overall performance, exceeding Token-level SFT by 3.98 ACC and 4.46 Macro-F1 points. However, all structured SFT variants remain below Label-only SFT, consistent with recent observations in generative relevance modeling ~\citep{zeng2026xhs,che2026graph}. Starting from the same CB-SFT checkpoint, GRPO and StepGRPO both improve performance. CB-GRPO further outperforms StepGRPO by 1.24 ACC and 1.53 Macro-F1 points. Appendix~\ref{sec:additional-ablations} examines the dependence of RL gains on SFT initialization and compares RL objective variants.

\textbf{Performance Across Relevance Classes.}
CB-GRPO improves F1 over Label-only SFT across all three relevance classes. The largest gain is 2.86 points for partially relevant QIs (label 1). Appendix~\ref{app:case-studies} provides illustrative interactions for both decision paths.

\subsection{Ablation Studies}
\label{sec:ablation}

Table~\ref{tab:ablation} reports ablations on the pooled 60K evaluation set. Dynamic sampling is disabled in the CBO component and rule interaction ablations, and examined separately in the final block.

\begin{table}[t]
\centering
\small
\setlength{\tabcolsep}{2pt}
\renewcommand{\arraystretch}{1.05}

\begin{tabular*}{\linewidth}{@{\extracolsep{\fill}}lrr@{}}
\toprule
\textbf{Variant} & \textbf{Scores} & $\boldsymbol{\Delta}$ \\
\midrule
\rowcolor[gray]{0.96}
\multicolumn{3}{l}{\textbf{(a) CBO components}} \\
w/o active stage averaging & 84.74 / 82.48 & $-0.53$ / $-0.61$ \\
w/o equal unit weighting & 73.31 / 61.61 & $-11.96$ / $-21.48$ \\
\textbf{Full CBO} & \textbf{85.27 / 83.09} & -- \\
\midrule
\rowcolor[gray]{0.96}
\multicolumn{3}{l}{\textbf{(b) Rule interaction}} \\
w/o rule interaction & 84.20 / 81.90 & $-1.07$ / $-1.19$ \\
\textbf{Full rule interaction} & \textbf{85.27 / 83.09} & -- \\
\midrule
\rowcolor[gray]{0.96}
\multicolumn{3}{l}{\textbf{(c) Dynamic sampling}} \\
w/o dynamic sampling & 85.27 / 83.09 & $-0.56$ / $-0.68$ \\
w/o High/Mid in sampling & 85.24 / 83.04 & $-0.59$ / $-0.73$ \\
\textbf{Full dynamic sampling} & \textbf{85.83 / 83.77} & -- \\
\bottomrule
\end{tabular*}
\caption{Ablation results after RL. Scores are Overall ACC / Macro-F1 (\%); $\Delta$ is the difference
from the full variant in each block, in percentage points. Repeated 85.27/83.09 entries denote the same run.}
\label{tab:ablation}
\end{table}

\textbf{CBO Components.}
We ablate the two structural weighting choices in
Eq.~\eqref{eq:cb-weight}.
\emph{Without active stage averaging} pools the High and Mid tokens within each of $S$, $R$, and $D$ before taking a token mean, while retaining equal unit weights.
\emph{Without equal unit weighting} weights each unit by its token count within the trajectory, while retaining active stage averaging. Each variant is applied throughout SFT and RL, with RL initialized from its corresponding SFT checkpoint; the training QIs and reward definitions are unchanged. Removing active stage averaging reduces final Overall ACC/Macro-F1 by 0.53/0.61 points, whereas removing equal unit weighting causes a much larger decline of 11.96/21.48 points (Table~\ref{tab:ablation}(a)). Without equal unit weighting, performance is already lower after SFT (78.04/74.83 versus 81.48/79.22) and decreases further during RL. Removing active stage averaging leaves SFT performance similar but
reduces performance after RL. Appendix~\ref{sec:cbo-component-stages} reports results after SFT and RL separately; Appendix~\ref{sec:sft-init-ablation} further examines the effect of SFT initialization.

\begin{figure}[t]
\centering
\includegraphics[width=\linewidth]{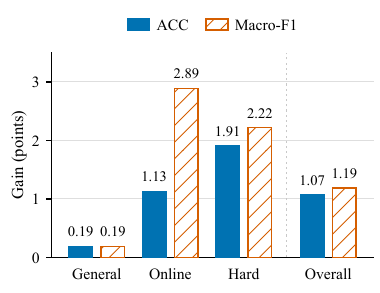}
\caption{Gains from rule interaction in ACC and Macro-F1 across evaluation subsets, in percentage points.}
\label{fig:rule-ablation}
\end{figure}

\textbf{Rule Interaction.}
We remove rule interaction throughout SFT and RL, including the rule index, rule selection, and returned rule texts. Rationales are regenerated without rule access (Appendix~\ref{app:rule-ablation-protocol}). Both variants undergo SFT and RL on the same training QIs and labels. Rule interaction improves Overall ACC/Macro-F1 by 1.07/1.19 points. The gains are larger on Online and Hard than on General (Figure~\ref{fig:rule-ablation}), reaching +2.89 Macro-F1 on Online and +1.91 ACC on Hard.

\textbf{Dynamic Sampling.}
We fix the CB-SFT initialization, CBO aggregation, and number of training steps. We compare full dynamic sampling with no dynamic sampling and with a variant that uses only prediction reward variation for group selection. Both samplers use identical quotas per gold label. Full dynamic sampling improves Overall ACC/Macro-F1 by
0.56/0.68 points over no sampling and by 0.59/0.73 points over using prediction rewards alone.

\section{Conclusion}
We introduced a framework for e-commerce relevance modeling that learns which fine-grained domain rules to invoke during structured post-training. The model selects applicable rules from a compact index and reasons over the returned rule texts through cascaded relevance decisions. To prevent longer semantic components and deeper trajectories from receiving disproportionate optimization weight, we proposed CBO, which balances training objectives across semantic units and active decision stages in both SFT and GRPO. Experiments demonstrate improvements over label-only and structured training baselines, while ablations show that semantic-unit balancing is particularly important, with complementary gains from active-stage averaging, rule interaction, and dynamic sampling. These results highlight aggregation across semantic units and decision stages as a distinct design dimension in structured post-training, alongside supervision design.

\section*{Limitations}
Although our framework improves F1 across all three relevance classes, partially relevant QIs still have the lowest F1. Distinguishing partial relevance from both irrelevance and full relevance therefore remains an area for improvement. Our ablations also show that RL gains depend on the SFT initialization under the fixed RL data and training configuration; both RL objectives improve performance from CB-SFT but reduce it from Token-level SFT in this configuration. Finally, dynamic sampling can require additional rollouts to identify informative groups, increasing generation cost even when training steps are matched. Future work could explore explicit rewards for rule selection and application, stronger supervision for intermediate relevance judgments, and more sample-efficient group selection.

\section*{Acknowledgments}
This research was supported by the National Natural Science Foundation of China under Grant 72571017.


\bibliography{main}

@misc{deepseekai2026deepseekv4highlyefficientmilliontoken,
      title={DeepSeek-V4: Towards Highly Efficient Million-Token Context Intelligence}, 
      author={DeepSeek-AI and Anyi Xu and Bangcai Lin and Bing Xue and Bingxuan Wang and Bingzheng Xu and Bochao Wu and Bowei Zhang and Chaofan Lin and Chen Dong and Chenchen Ling and Chengda Lu and Chenggang Zhao and Chengqi Deng and Chengyu Hou and Chenhao Xu and Chenze Shao and Chong Ruan and Conner Sun and Damai Dai and Daya Guo and Dejian Yang and Deli Chen and Donghao Li and Dongjie Ji and Erhang Li and Fang Wei and Fangyun Lin and Fangzhou Yuan and Feiyu Xia and Fucong Dai and Guangbo Hao and Guanting Chen and Guoai Cao and Guolai Meng and Guowei Li and Han Yu and Han Zhang and Hanwei Xu and Hao Li and Haofen Liang and Haoling Zhang and Haoming Luo and Haoran Wei and Haotian Yuan and Haowei Zhang and Haowen Luo and Haoyu Chen and Haozhe Ji and Hengqing Zhang and Honghui Ding and Hongxuan Tang and Huanqi Cao and Huazuo Gao and Hui Qu and Hui Zeng and J Yang and JQ Zhu and Jia Luo and Jia Song and Jia Yu and Jialiang Huang and Jialu Cai and Jian Liang and Jiangting Zhou and Jiasheng Ye and Jiashi Li and Jiaxin Xu and Jiewen Hu and Jieyu Yang and Jin Chen and Jin Yan and Jingchang Chen and Jingli Zhou and Jingting Xiang and Jingyang Yuan and Jingyuan Cheng and Jingzi Zhou and Jinhua Zhu and Jiping Yu and Joseph Sun and Jun Ran and Junguang Jiang and Junjie Qiu and Junlong Li and Junmin Zheng and Junxiao Song and Kai Dong and Kaige Gao and Kang Guan and Kexing Zhou and Kezhao Huang and Kuai Yu and Lean Wang and Lecong Zhang and Lei Wang and Leyi Xia and Li Zhang and Liang Zhao and Lihua Guo and Lingxiao Luo and Linwang Ma and Linyan Zhu and Litong Wang and Liyu Cai and Liyue Zhang and Longhao Chen and MS Di and MY Xu and Max Mei and Miaojun Wang and Mingchuan Zhang and Minghua Zhang and Minghui Tang and Mingming Li and Mingxu Zhou and Minmin Han and Ning Wang and Panpan Huang and Panpan Wang and Peixin Cong and Peiyi Wang and Peng Zhang and Qiancheng Wang and Qihao Zhu and Qingyang Li and Qinyu Chen and Qiushi Du and Qiwei Jiang and Rui Tian and Ruifan Xu and Ruijie Lu and Ruiling Xu and Ruiqi Ge and Ruisong Zhang and Ruizhe Pan and Runji Wang and Runqian Chen and Runqiu Yin and Runxin Xu and Ruomeng Shen and Ruoyu Zhang and Ruyi Chen and SH Liu and Shanghao Lu and Shangmian Sun and Shangyan Zhou and Shanhuang Chen and Shaofei Cai and Shaoheng Nie and Shaoqing Wu and Shaoyuan Chen and Shengding Hu and Shengyu Liu and Shiqiang Hu and Shirong Ma and Shiyu Wang and Shuiping Yu and Shunfeng Zhou and Shuting Pan and Shuying Yu and Songyang Zhou and Tao Ni and Tao Yun and Tian Jin and Tian Pei and Tian Ye and Tianle Lin and Tianran Ji and Tianyi Cui and Tianyuan Yue and Tingting Yu and Tun Wang and W Zhang and WL Xiao and Wangding Zeng and Wei An and Weilin Zhao and Wen Liu and Wenfeng Liang and Wenjie Pang and Wenjing Luo and Wenjing Yao and Wenjun Gao and Wenkai Yang and Wenlve Huang and Wenqing Hou and Wentao Zhang and Wenting Ma and Xi Gao and Xiang He and Xiangwen Wang and Xianzu Wang and Xiao Bi and Xiaodong Liu and Xiaohan Wang and Xiaokang Chen and Xiaokang Zhang and Xiaotao Nie and Xiaowen Sun and Xiaoxiang Wang and Xin Cheng and Xin Liu and Xin Xie and Xingchao Liu and Xingchen Liu and Xingkai Yu and Xingyou Li and Xinyu Yang and Xinyu Zhang and Xu Chen and Xuanyu Wang and Xuecheng Su and Xueyin Chen and Xuheng Lin and Xuwei Fu and YC Yan and YQ Wang and YW Ma and Yanfeng Luo and Yang Zhang and Yanhong Xu and Yanru Ma and Yanwen Huang and Yao Li and Yao Li and Yao Xu and Yao Zhao and Yaofeng Sun and Yaohui Wang and Yi Qian and Yi Shao and Yi Yu and Yichao Zhang and Yifan Ding and Yifan Shi and Yijia Wu and Yiliang Xiong and Yiling Ma and Ying He and Ying Tang and Ying Zhou and Yingjia Luo and Yinmin Zhong and Yishi Piao and Yisong Wang and Yixiang Zhang and Yixiao Chen and Yixuan Tan and Yixuan Wei and Yiyang Ma and Yiyuan Liu and Yonglun Yang and Yongqiang Guo and Yongtong Wu and Yu Wu and YuKun Li and Yuan Cheng and Yuan Ou and Yuanfan Xu and Yuanhao Li and Yuduan Wang and Yuehan Yang and Yuer Xu and Yuhan Wu and Yuhao Meng and Yuheng Zou and Yukun Zha and Yunfan Xiong and Yupeng Chen and Yuping Lin and Yuqian Cao and Yuqian Wang and Yushun Zhang and Yuting Yan and Yutong Lin and Yuxian Gu and Yuxiang Luo and Yuxiang You and Yuxuan Liu and Yuxuan Zhou and Yuyang Zhou and Yuzhen Huang and ZF Wu and Zehao Wang and Zehua Zhao and Zehui Ren and Zekai Zhang and Zhangli Sha and Zhe Fu and Zhe Ju and Zhean Xu and Zhenda Xie and Zhengyan Zhang and Zheren Gao and Zhewen Hao and Zhibin Gou and Zhicheng Ma and Zhigang Yan and Zhihong Shao and Zhixian Huang and Zhixuan Chen and Zhiyu Wu and Zhizhou Ren and Zhongyu Wu and Zhuoshu Li and Zhuping Zhang and Zian Xu and Zihao Wang and Zihua Qu and Zihui Gu and Zijia Zhu and Zilin Li and Zipeng Zhang and Ziwei Xie and Ziyi Gao and Ziyi Wan and Zizheng Pan and Zongqing Yao},
      year={2026},
      eprint={2606.19348},
      archivePrefix={arXiv},
      primaryClass={cs.CL},
      url={https://arxiv.org/abs/2606.19348}, 
}

@misc{qwen37,
    title = {{Qwen3.7}: The Agent Frontier},
    url = {https://qwen.ai/blog?id=qwen3.7},
    author = {{Qwen Team}},
    month = {May},
    year = {2026}
}

@misc{chen2026kcare,
      title={K-CARE: Knowledge-driven Symmetrical Contextual Anchoring and Analogical Prototype Reasoning for E-commerce Relevance}, 
    author = {Chen, Yifei and Tian, Zhixing and Wang, Chenyang and Cheng, Ziguang},
    year={2026},
      eprint={2604.25683},
      archivePrefix={arXiv},
      primaryClass={cs.IR},
      url={https://arxiv.org/abs/2604.25683}, 
}

@misc{lu2026rair,
      title={RAIR: A Rule-Aware Benchmark Uniting Challenging Long-Tail and Visual Salience Subset for E-commerce Relevance Assessment}, 
      author={Chenji Lu and Zhuo Chen and Hui Zhao and Zhenyi Wang and Pengjie Wang and Chuan Yu and Jian Xu},
      year={2026},
      eprint={2512.24943},
      archivePrefix={arXiv},
      primaryClass={cs.IR},
      url={https://arxiv.org/abs/2512.24943}, 
}

@misc{yang2025qwen3,
      title={Qwen3 Technical Report}, 
      author={An Yang and Anfeng Li and Baosong Yang and Beichen Zhang and Binyuan Hui and Bo Zheng and Bowen Yu and Chang Gao and Chengen Huang and Chenxu Lv and Chujie Zheng and Dayiheng Liu and Fan Zhou and Fei Huang and Feng Hu and Hao Ge and Haoran Wei and Huan Lin and Jialong Tang and Jian Yang and Jianhong Tu and Jianwei Zhang and Jianxin Yang and Jiaxi Yang and Jing Zhou and Jingren Zhou and Junyang Lin and Kai Dang and Keqin Bao and Kexin Yang and Le Yu and Lianghao Deng and Mei Li and Mingfeng Xue and Mingze Li and Pei Zhang and Peng Wang and Qin Zhu and Rui Men and Ruize Gao and Shixuan Liu and Shuang Luo and Tianhao Li and Tianyi Tang and Wenbiao Yin and Xingzhang Ren and Xinyu Wang and Xinyu Zhang and Xuancheng Ren and Yang Fan and Yang Su and Yichang Zhang and Yinger Zhang and Yu Wan and Yuqiong Liu and Zekun Wang and Zeyu Cui and Zhenru Zhang and Zhipeng Zhou and Zihan Qiu},
      year={2025},
      eprint={2505.09388},
      archivePrefix={arXiv},
      primaryClass={cs.CL},
      url={https://arxiv.org/abs/2505.09388}, 
}

@misc{jin2026core,
      title={CORE: A Unified Cascaded Ordinal Relevance Estimation Framework for E-commerce Search}, 
      author={Zhi Jin and Xi Wang and Yunfei Li and Guojun Liu and Qingsong Hua and Wei Lin},
      year={2026},
      eprint={2607.24417},
      archivePrefix={arXiv},
      primaryClass={cs.IR},
      url={https://arxiv.org/abs/2607.24417}, 
}

@misc{shao2024deepseekmath,
      title={DeepSeekMath: Pushing the Limits of Mathematical Reasoning in Open Language Models}, 
      author={Zhihong Shao and Peiyi Wang and Qihao Zhu and Runxin Xu and Junxiao Song and Xiao Bi and Haowei Zhang and Mingchuan Zhang and Y. K. Li and Y. Wu and Daya Guo},
      year={2024},
      eprint={2402.03300},
      archivePrefix={arXiv},
      primaryClass={cs.CL},
      url={https://arxiv.org/abs/2402.03300}, 
}

@misc{zeng2026balanced,
      title={Balanced Aggregation: Understanding and Fixing Aggregation Bias in GRPO}, 
      author={Zhiyuan Zeng and Jiameng Huang and Zhangyue Yin and Jiashuo Liu and Ziniu Li and Bingrui Li and Yuhao Wu and Yining Zheng and Ge Zhang and Wenhao Huang and Xipeng Qiu},
      year={2026},
      eprint={2605.04077},
      archivePrefix={arXiv},
      primaryClass={cs.LG},
      url={https://arxiv.org/abs/2605.04077}, 
}

@inproceedings{hu2025openrlhf,
      title={OpenRLHF: An Easy-to-use, Scalable and High-performance RLHF Framework}, 
      author={Jian Hu and Xibin Wu and Wei Shen and Jason Klein Liu and Zilin Zhu and Weixun Wang and Songlin Jiang and Haoran Wang and Hao Chen and Bin Chen and Weikai Fang and Xianyu and Yu Cao and Haotian Xu and Yiming Liu},
      year={2025},
      booktitle = {Proceedings of the 2025 Conference on Empirical Methods
             in Natural Language Processing: System Demonstrations},
        month = nov,
        address = {Suzhou, China},
        publisher = {Association for Computational Linguistics},
        pages = {656--666},
        doi = {10.18653/v1/2025.emnlp-demos.48},
        url = {https://aclanthology.org/2025.emnlp-demos.48/}
}

@misc{shen2026requirement,
      title={Requirement--Evidence Alignment for Compositional E-Commerce Queries}, 
      author={Weihao Shen and Wei Chen and Fuwei Zhang and Meng Yuan and Yuqin Lan and Guojun Liu and Qingsong Hua and Wei Lin and Fuzhen Zhuang},
      year={2026},
      eprint={2608.02500},
      archivePrefix={arXiv},
      primaryClass={cs.IR},
      url={https://arxiv.org/abs/2608.02500}, 
}

@misc{nvidia2026nemotron3super,
      title={Nemotron 3 Super: Open, Efficient Mixture-of-Experts Hybrid Mamba-Transformer Model for Agentic Reasoning}, 
      author={Aakshita Chandiramani and Aaron Blakeman and Abdullahi Olaoye and Abhibha Gupta and Abhilash Somasamudramath and Abhinav Khattar and Adeola Adesoba and Adi Renduchintala and Adil Asif and Aditya Agrawal and Aditya Vavre and Ahmad Kiswani and Aishwarya Padmakumar and Ajay Hotchandani and Akanksha Shukla and Akhiad Bercovich and Aleksander Ficek and Aleksandr Shaposhnikov and Alex Gronskiy and Alex Kondratenko and Alex Neefus and Alex Steiner and Alex Yang and Alexander Bukharin and Alexander Young and Ali Hatamizadeh and Ali Taghibakhshi and Alina Galiautdinova and Alisa Liu and Alok Kumar and Ameya Sunil Mahabaleshwarkar and Amir Klein and Amit Zuker and Amnon Geifman and Anahita Bhiwandiwalla and Ananth Subramaniam and Andrew Tao and Anjaney Shrivastava and Anjulie Agrusa and Ankur Srivastava and Ankur Verma and Ann Guan and Anna Shors and Annamalai Chockalingam and Anubhav Mandarwal and Aparnaa Ramani and Arham Mehta and Arti Jain and Arun Venkatesan and Asha Anoosheh and Ashwath Aithal and Ashwin Poojary and Asif Ahamed and Asit Mishra and Asli Sabanci Demiroz and Asma Kuriparambil Thekkumpate and Atefeh Sohrabizadeh and Avinash Kaur and Ayush Dattagupta and Barath Subramaniam Anandan and Bardiya Sadeghi and Barnaby Simkin and Ben Lanir and Benedikt Schifferer and Benjamin Chislett and Besmira Nushi and Bilal Kartal and Bill Thiede and Bita Darvish Rouhani and Bobby Chen and Boris Ginsburg and Brandon Norick and Branislav Kisacanin and Brian Yu and Bryan Catanzaro and Buvaneswari Mani and Carlo del Mundo and Chankyu Lee and Chanran Kim and Chantal Hwang and Chao Ni and Charles Wang and Charlie Truong and Cheng-Ping Hsieh and Chenhan Yu and Chenjie Luo and Cherie Wang and Chetan Mungekar and Chintan Patel and Chris Alexiuk and Chris Holguin and Chris Wing and Christian Munley and Christopher Parisien and Chuck Desai and Chunyang Sheng and Collin Neale and Cyril Meurillon and Dakshi Kumar and Dan Gil and Dan Su and Dane Corneil and Daniel Afrimi and Daniel Burkhardt Eliuth Triana and Daniel Egert and Daniel Fatade and Daniel Lo and Daniel Rohrer and Daniel Serebrenik and Daniil Sorokin and Daria Gitman and Daria Levy and Darko Stosic and David Edelsohn and David Messina and David Mosallanezhad and David Tamok and Deena Donia and Deepak Narayanan and Devin O'Kelly and Dheeraj Peri and Dhruv Nathawani and Di Wu and Dima Rekesh and Dina Yared and Divyanshu Kakwani and Dmitry Konyagin Brandon Tuttle and Dong Ahn and Dongfu Jiang and Dorrin Poorkay and Douglas O'Flaherty and Duncan Riach and Dusan Stosic and Dustin Van Stee and Edgar Minasyan and Edward Lin and Eileen Peters Long and Elad Segal and Elena Lantz and Elena Lewis and Ellie Evans and Elliott Ning and Eric Chung and Eric Harper and Eric Pham-Hung and Eric W. Tramel and Erick Galinkin and Erik Pounds and Esti Etrog and Evan Briones and Evan Wu and Evelina Bakhturina and Evgeny Tsykunov and Ewa Dobrowolska and Farshad Saberi Movahed and Farzan Memarian and Fay Wang and Fei Jia and Felipe Soares and Felipe Vieira Frujeri and Feng Chen and Fengguang Lin and Ferenc Galko and Fortuna Zhang and Frankie Siino and Frida Hou and Gantavya Bhatt and Gargi Prasad and Geethapriya Venkataramani and Geetika Gupta and George Armstrong and Gerald Shen and Giulio Borghesi and Gordana Neskovic and Gorkem Batmaz and Grace Lam and Grace Wu and Greg Pauloski and Greyson Davis and Grigor Nalbandyan and Guoming Zhang and Guy Farber and Guyue Huang and Haifeng Qian and Haran Kumar Shiv Kumar and Harry Kim and Harsh Sharma and Hayate Iso and Hayley Ross and Herbert Hum and Herman Sahota and Hexin Wang and Himanshu Soni and Hiren Upadhyay and Huy Nguyen and Iain Cunningham and Ido Galil and Ido Shahaf and Igino Padovani and Igor Gitman and Igor Shovkun and Ikroop Dhillon and Ilya Loshchilov and Ingrid Kelly and Itamar Schen and Itay Levy and Ivan Moshkov and Izik Golan and Izzy Putterman and Jain Tu and Jan Baczek and Jan Kautz and Jane Polak Scowcroft and Janica Rosenberg and Jared Casper and Jarrod Pflum and Jason Grant and Jason Sewall and Jatin Mitra and Jeffrey Glick and Jenny Chen and Jesse Oliver and Jiacheng Xu and Jiafan Zhu and Jialin Song and Jian Zhang and Jiaqi Zeng and Jie Lou and Jill Milton and Jim Chow and Jimmy Zhang and Jinhang Choi and Jining Huang and Jocelyn Huang and Joel Caruso and Joey Conway and Joey Guman and Johan Jatko and John Kamalu and Johnny Greco and Jonathan Cohen and Jonathan Raiman and Joseph Jennings and Joyjit Daw and Juan Yu and Julio Tapia and Junkeun Yi and Jupinder Parmar and Jyothi Achar and Kari Briski and Kartik Mattoo and Katherine Cheung and Katherine Luna and Keith Wyss and Kevin Shih and Kezhi Kong and Khanh Nguyen and Khushi Bhardwaj and Kirill Buryak and Kirthi Shankar Sivamani and Konstantinos Krommydas and Kris Murphy and Krishna C. Puvvada and Krzysztof Pawelec and Kumar Anik and Laikh Tewari and Laya Sleiman and Leo Du and Leon Derczynski and Li Ding and Lilach Ilan and Lingjie Wu and Lizzie Wei and Luis Vega and Lun Su and Maarten Van Segbroeck and Maer Rodrigues de Melo and Magaret Zhang and Mahan Fathi and Makesh Narsimhan Sreedhar and Makesh Sreedhar and Makesh Tarun Chandran and Manuel Reyes Gomez and Maor Ashkenazi and Marc Cuevas and Marc Romeijn and Margaret Zhang and Mark Cai and Mark Gabel and Markus Kliegl and Martyna Patelka and Maryam Moosaei and Matthew Varacalli and Matvei Novikov and Mauricio Ferrato and Mehrzad Samadi and Melissa Corpuz and Meng Xin and Mengdi Wang and Mengru Wang and Meredith Price and Micah Schaffer and Michael Andersch and Michael Boone and Michael Evans and Michael Z Wang and Miguel Martinez and Mikail Khona and Mike Chrzanowski and Mike Hollinger and Mingyuan Ma and Minseok Lee and Mohammad Dabbah and Mohammad Shoeybi and Mostofa Patwary and Nabin Mulepati and Nader Khalil and Najeeb Nabwani and Nancy Agarwal and Nanthini Balasubramaniam and Narimane Hennouni and Narsi Kodukula and Natalie Hereth and Nathaniel Pinckney and Nave Assaf and Negar Habibi and Nestor Qin and Neta Zmora and Netanel Haber and Nick Reamaroon and Nickson Quak and Nidhi Bhatia and Nikhil Jukar and Nikki Pope and Nikolai Ludwig and Nima Tajbakhsh and Nir Ailon and Nirmal Juluru and Nirmalya De and Nowel Pitt and Oleg Rybakov and Oleksii Hrinchuk and Oleksii Kuchaiev and Olivier Delalleau and Oluwatobi Olabiyi and Omer Ullman Argov and Omri Almog and Omri Puny and Oren Tropp and Otavio Padovani and Ouye Xie and Parth Chadha and Pasha Shamis and Paul Gibbons and Pavlo Molchanov and Peter Belcak and Peter Jin and Pinky Xu and Piotr Januszewski and Pooya Jannaty and Prachi Shevate and Pradeep Thalasta and Pranav Prashant Thombre and Prasoon Varshney and Prerana Gambhir and Pritam Gundecha and Przemek Tredak and Qing Miao and Qiyu Wan and Quan Tran Minh and Rabeeh Karimi Mahabadi and Rachel Oberman and Rachit Garg and Rahul Kandu and Raina Zhong and Ran El-Yaniv and Ran Zilberstein and Rasoul Shafipour and Renee Yao and Renjie Pi and Richard Mazzarese and Richard Wang and Rick Izzo and Ridhima Singla and Rima Shahbazyan and Rishabh Garg and Ritika Borkar and Ritu Gala and Riyad Islam and Robert Clark and Robert Hesse and Roger Waleffe and Rohit Varma Kalidindi and Rohit Watve and Roi Koren and Ron Fan and Ruchika Kharwar and Ruisi Cai and Ruoxi Zhang and Russell J. Hewett and Ryan Prenger and Ryan Timbrook and Ryota Egashira and Sadegh Mahdavi and Sagar Singh Ashutosh Joshi and Sahil Modi and Samuel Kriman and Sandeep Pombra and Sanjay Kariyappa and Sanjeev Satheesh and Santiago Pombo and Saori Kaji and Satish Pasumarthi and Saurav Mishra and Saurav Muralidharan and Scott Hara and Sean Narenthiran and Sebastian Rogawski and Seonjin Na and Seonmyeong Bak and Sepehr Sameni and Seth Poulos and Shahar Mor and Shantanu Acharya and Shaona Ghosh Adam Lord and Sharath Turuvekere Sreenivas and Shaun Kotek and Shaya Gharghabi and Shelby Thomas and Sheng-Chieh Lin and Shibani Likhite and Shiqing Fan and Shiyang Chen and Shreya Gopal and Shrimai Prabhumoye and Shubham Pachori and Shubham Toshniwal and Shuo Zhang and Shuoyang Ding and Shyam Renjith and Shyamala Prayaga and Siddhartha Jain and Simeng Sun and Sirisha Rella and Sirshak Das and Smita Ithape and Sneha Harishchandra S and Somshubra Majumdar and Soumye Singhal and Sri Harsha Singudasu and Sriharsha Niverty and Stas Sergienko and Stefana Gloginic and Stefania Alborghetti and Stephen Ge and Stephen McCullough and Sugam Dipak Devare and Suguna Varshini Velury and Sukrit Rao and Sumeet Kumar Barua and Sunny Gai and Suseella Panguluri and Sushil Koundinyan and Swathi Patnam and Sweta Priyadarshi and Swetha Bhendigeri and Syeda Nahida Akter and Sylendran Arunagiri and Tailling Yuan and Talor Abramovich and Tan Bui and Tan Yu and Terry Kong and Thanh Do and Thomas Gburek and Thorgane Marques and Tiffany Moore and Tijmen Blankevoort and Tim Moon and Timothy Ma and Tiyasa Mitra and Tomasz Grzegorzek and Tomer Asida and Tomer Bar Natan and Tomer Keren and Tomer Ronen and Traian Rebedea and Trenton Starkey and Tugrul Konuk and Twinkle Vashishth and Tyler Condensa and Udi Karpas and Ushnish De and Vahid Noorozi and Vahid Noroozi and Vanshil Atul Shah and Veena Vaidyanathan and Venkat Srinivasan and Venmugil Elango and Victor Cui and Vijay Korthikanti and Vikas Mehta and Virginia Adams and Virginia Wu and Vitaly Kurin and Vitaly Lavrukhin and Vladimir Anisimov and Wan Seo and Wanli Jiang and Wasi Uddin Ahmad and Wei Du and Wei Ping and Wei-Ming Chen and Wendy Quan and Wenliang Dai and Wenwen Gao and Will Jennings and William Zhang and Xiaowei Ren and Xiaowen Xin and Xin Li and Yang Yu and Yangyi Chen and Yaniv Galron and Yashaswi Karnati and Yejin Choi and Yev Meyer and Yi-Fu Wu and Yian Zhang and Ying Lin and Yonatan Geifman and Yonggan Fu and Yoshi Suhara and Youngeun Kwon and Yuan Zhang and Yuki Huang and Zach Moshe and Zhilin Wang and Zhiyu Cheng and Zhongbo Zhu and Zhuolin Yang and Zihan Liu and Zijia Chen and Zijie Yan and Zuhair Ahmed},
      year={2026},
      eprint={2604.12374},
      archivePrefix={arXiv},
      primaryClass={cs.LG},
      url={https://arxiv.org/abs/2604.12374}, 
}

@article{che2026graph,
  title={Graph-GRPO: Dependency-Aware Credit Assignment for Generative E-commerce Search Relevance},
  author={Che, Jiarui and Chen, Yifei and Tian, Zhixing and Wang, Chenyang and Cheng, Ziguang},
  journal={arXiv preprint arXiv:2605.31003},
  year={2026}
}

@article{zhang2026answer,
  author       = {Shijie Zhang and
                  Xiang Guo and
                  Rujun Guo and
                  Shaoyu Liu and
                  Xiaozhao Wang and
                  Guanjun Jiang and
                  Kevin Zhang},
  title        = {Answer First, Reason Later: Aligning Search Relevance via Mode-Balanced
                  Reinforcement Learning},
  journal      = {CoRR},
  volume       = {abs/2602.10006},
  year         = {2026},
  url          = {https://doi.org/10.48550/arXiv.2602.10006},
  doi          = {10.48550/ARXIV.2602.10006},
  eprinttype   = {arXiv},
  eprint       = {2602.10006},
  bibsource    = {dblp computer science bibliography, https://dblp.org}
}

@inproceedings{sheng2025Hybrid,
author = {Sheng, Guangming and Zhang, Chi and Ye, Zilingfeng and Wu, Xibin and Zhang, Wang and Zhang, Ru and Peng, Yanghua and Lin, Haibin and Wu, Chuan},
title = {HybridFlow: A Flexible and Efficient RLHF Framework},
year = {2025},
isbn = {9798400711961},
publisher = {Association for Computing Machinery},
address = {New York, NY, USA},
url = {https://doi.org/10.1145/3689031.3696075},
doi = {10.1145/3689031.3696075},
booktitle = {Proceedings of the Twentieth European Conference on Computer Systems},
pages = {1279–1297},
numpages = {19},
location = {Rotterdam, Netherlands},
series = {EuroSys '25}
}

@inproceedings{hu2022lora,
author = {Hu, Edward J. and Shen, Yelong and Wallis, Phillip and Allen-Zhu, Zeyuan and Yuanzhi  Li and Wang, Shean and Wang, Lu and Chen, Weizhu},
title = {LoRA: Low-Rank Adaptation of Large Language Models},
booktitle = {ICLR 2022},
year = {2022},
month = {April},
url = {https://www.microsoft.com/en-us/research/publication/lora-low-rank-adaptation-of-large-language-models/},
}

@inproceedings{yu2025dapo,
 author = {Yu, Qiying and Zhang, Zheng and Zhu, Ruofei and Yuan, Yufeng and Zuo, Xiaochen and Yue, Yu and Dai, Weinan and Fan, Tiantian and Liu, Gaohong and Liu, Juncai and Liu, Lingjun and Liu, Xin and Lin, Haibin and Lin, Zhiqi and Ma, Bole and Sheng, Guangming and Tong, Yuxuan and Zhang, Chi and Zhang, Mofan and Zhang, Ru and Zhang, Wang and Zhu, Hang and Zhu, Jinhua and Chen, Jiaze and Chen, Jiangjie and Wang, Chengyi and Yu, Hongli and Song, Yuxuan and Wei, Xiangpeng and Zhou, Hao and Liu, Jingjing and Ma, Wei-Ying and Zhang, Ya-Qin and Yan, Lin and Wu, Yonghui and Wang, Mingxuan},
 booktitle = {Advances in Neural Information Processing Systems},
 doi = {10.52202/085713-3775},
 editor = {D. Belgrave and C. Zhang and H. Lin and R. Pascanu and P. Koniusz and M. Ghassemi and N. Chen},
 pages = {113222--113244},
 publisher = {Curran Associates, Inc.},
 title = {DAPO: An Open-Source LLM Reinforcement Learning System at Scale},
 url = {https://proceedings.neurips.cc/paper_files/paper/2025/file/a4277440d50f1f15d2cb4c14f7e0c0d2-Paper-Conference.pdf},
 volume = {38, Main Conference},
 year = {2025}
}

@inproceedings{gao2026divagrpo,
 author = {Gao, Haowen and Zhang, Zhenyu and Pang, Liang and Guo, Fangda and Dou, Hongjian and Lv, Guannan and Liu, Shaoguo and Gao, Tingting and Shen, Huawei and Cheng, Xueqi },
 booktitle = {International Conference on Learning Representations},
 editor = {C. Vondrick and B. Hariharan and C. Raffel and L. Pinto and D. Yang and A. Faust},
 pages = {34756--34790},
 title = {DIVA-GRPO: Enhancing Multimodal Reasoning through Difficulty-Adaptive Variant Advantage},
 url = {https://proceedings.iclr.cc/paper_files/paper/2026/file/3adaa3ccd68cf934455f871f95cc95de-Paper-Conference.pdf},
 volume = {2026},
 year = {2026}
}

@inproceedings{zeng2026xhs,
author = {Zeng, Ziyang and Jing, Heming and Chen, Jindong and Li, Xiangli and Liu, Hongyu and He, Yixuan and Li, Zhengyu and Sun, Yige and Xie, Zheyong and Yang, Yuqing and Cao, Shaosheng and Fan, Jun and Wu, Yi and Hu, Yao},
title = {Optimizing Generative Ranking Relevance via Reinforcement Learning in Xiaohongshu Search},
year = {2026},
isbn = {9798400722585},
publisher = {Association for Computing Machinery},
address = {New York, NY, USA},
url = {https://doi.org/10.1145/3770854.3783917},
doi = {10.1145/3770854.3783917},
booktitle = {Proceedings of the 32nd ACM SIGKDD Conference on Knowledge Discovery and Data Mining V.1},
pages = {2551–2561},
numpages = {11},
location = {Republic of Korea},
series = {KDD '26}
}

@inproceedings{lin2024deep,
author = {Lin, Zhe and Tan, Jiwei and Ou, Dan and Chen, Xi and Yao, Shaowei and Zheng, Bo},
title = {Deep Bag-of-Words Model: An Efficient and Interpretable Relevance Architecture for Chinese E-Commerce},
year = {2024},
isbn = {9798400704901},
publisher = {Association for Computing Machinery},
address = {New York, NY, USA},
url = {https://doi.org/10.1145/3637528.3671559},
doi = {10.1145/3637528.3671559},
booktitle = {Proceedings of the 30th ACM SIGKDD Conference on Knowledge Discovery and Data Mining},
pages = {5398–5408},
numpages = {11},
location = {Barcelona, Spain},
series = {KDD '24}
}

@inproceedings{liu2024boosting,
author = {Liu, Hong and Gong, Saisai and Ji, Yixin and Wu, Kaixin and Xu, Jia and Gu, Jinjie},
title = {Boosting LLM-based Relevance Modeling with Distribution-Aware Robust Learning},
year = {2024},
isbn = {9798400704369},
publisher = {Association for Computing Machinery},
address = {New York, NY, USA},
url = {https://doi.org/10.1145/3627673.3680052},
doi = {10.1145/3627673.3680052},
booktitle = {Proceedings of the 33rd ACM International Conference on Information and Knowledge Management},
pages = {4718–4725},
numpages = {8},
location = {Boise, ID, USA},
series = {CIKM '24}
}

@inproceedings{fang2025adore,
author = {Fang, Zheng and Xie, Donghao and Pang, Ming and Yuan, Chunyuan and Jiang, Xue and Peng, Changping and Lin, Zhangang and Luo, Zheng},
title = {ADORE: Autonomous Domain-Oriented Relevance Engine for E-commerce},
year = {2025},
isbn = {9798400715921},
publisher = {Association for Computing Machinery},
address = {New York, NY, USA},
url = {https://doi.org/10.1145/3726302.3731944},
doi = {10.1145/3726302.3731944},
booktitle = {Proceedings of the 48th International ACM SIGIR Conference on Research and Development in Information Retrieval},
pages = {4259–4263},
numpages = {5},
location = {Padua, Italy},
series = {SIGIR '25}
}

@inproceedings{dong2026taosr1,
author = {Dong, Chenhe and Yao, Shaowei and Jiao, Pengkun and Yang, Jianhui and Jin, Yiming and Huang, Zerui and Zhou, Xiaojiang and Ou, Dan and Tang, Haihong and Zheng, Bo},
title = {TaoSR1: The Thinking Model for E-commerce Relevance Search},
year = {2026},
isbn = {9798400722592},
publisher = {Association for Computing Machinery},
address = {New York, NY, USA},
url = {https://doi.org/10.1145/3770855.3818489},
doi = {10.1145/3770855.3818489},
booktitle = {Proceedings of the 32nd ACM SIGKDD Conference on Knowledge Discovery and Data Mining V.2},
pages = {7174–7184},
numpages = {11},
location = {Republic of Korea},
series = {KDD '26}
}

@inproceedings{tang2025lref,
author = {Tang, Tian and Tian, Zhixing and Zhu, Zhenyu and Wang, Chenyang and Hu, Haiqing and Tang, Guoyu and Liu, Lin and Xu, Sulong},
title = {LREF: A Novel LLM-based Relevance Framework for E-commerce Search},
year = {2025},
isbn = {9798400713316},
publisher = {Association for Computing Machinery},
address = {New York, NY, USA},
url = {https://doi.org/10.1145/3701716.3715246},
doi = {10.1145/3701716.3715246},
booktitle = {Companion Proceedings of the ACM on Web Conference 2025},
pages = {468–475},
numpages = {8},
location = {Sydney NSW, Australia},
series = {WWW '25}
}

@inproceedings{lu2026lore,
    title = "{L}o{RE}: Enhancing Search Relevance with Progressive Chain-of-Thought and Preference Alignment",
    author = "Lu, Chenji  and
      Chen, Zhuo  and
      Zhao, Hui  and
      Zeng, Zhiyuan  and
      Zhao, Gang  and
      Ren, Junjie  and
      Li, Haoran  and
      Liu, Songyan  and
      Wang, Pengjie  and
      Yu, Chuan  and
      Xu, Jian  and
      Zheng, Bo",
    editor = "Liakata, Maria  and
      Moreira, Viviane P.  and
      Zhang, Jiajun  and
      Jurgens, David",
    booktitle = "Findings of the {A}ssociation for {C}omputational {L}inguistics: {ACL} 2026",
    month = jul,
    year = "2026",
    address = "San Diego, California, United States",
    publisher = "Association for Computational Linguistics",
    url = "https://aclanthology.org/2026.findings-acl.1536/",
    doi = "10.18653/v1/2026.findings-acl.1536",
    pages = "30754--30768",
    ISBN = "979-8-89176-395-1"
}

@inproceedings{yang2026taosr,
author = {Yang, Jianhui and Jin, Yiming and Jiao, Pengkun and Dong, Chenhe and Huang, Zerui and Yao, Shaowei and Zhou, Xiaojiang and Ou, Dan and Tang, Haihong},
title = {TaoSR-AGRL: Adaptive Guided Reinforcement Learning Framework for E-commerce Search Relevance},
year = {2026},
isbn = {9798400723070},
publisher = {Association for Computing Machinery},
address = {New York, NY, USA},
url = {https://doi.org/10.1145/3774904.3792799},
doi = {10.1145/3774904.3792799},
booktitle = {Proceedings of the ACM Web Conference 2026},
pages = {7955–7966},
numpages = {12},
location = {United Arab Emirates},
series = {WWW '26}
}

@inproceedings{lin2026rest,
 author = {Lin, Zihan and Wang, Xiaohan and Cao, Jie and Chai, Jiajun and Yin, Guojun and Lin, Wei and He, Ran},
 booktitle = {International Conference on Learning Representations},
 editor = {C. Vondrick and B. Hariharan and C. Raffel and L. Pinto and D. Yang and A. Faust},
 pages = {83901--83945},
 title = {ResT: Reshaping Token-Level Policy Gradients for Tool-Use Large Language Models},
 url = {https://proceedings.iclr.cc/paper_files/paper/2026/file/8730837e119f6b5d1b25f6da1dc2c28a-Paper-Conference.pdf},
 volume = {2026},
 year = {2026}
}

@inproceedings{deng2026token,
 author = {Deng, Wenlong and Ren, Yi and Li, Yushu and Gong, Boying and Sutherland, Danica and Li, Xiaoxiao and Thrampoulidis, Christos},
 booktitle = {International Conference on Learning Representations},
 editor = {C. Vondrick and B. Hariharan and C. Raffel and L. Pinto and D. Yang and A. Faust},
 pages = {122109--122133},
 title = {Token Hidden Reward: Steering Exploration-Exploitation in Group Relative Deep Reinforcement Learning},
 url = {https://proceedings.iclr.cc/paper_files/paper/2026/file/c6989f4c36acb6f0e0fdd60f1c12e8a0-Paper-Conference.pdf},
 volume = {2026},
 year = {2026}
}

@inproceedings{zhao2025Explainable,
author = {Zhao, Gang and Zhang, Ximing and Lu, Chenji and Zhao, Hui and Wu, Tianshu and Wang, Pengjie and Xu, Jian and Zheng, Bo},
title = {Explainable LLM-driven Multi-dimensional Distillation for E-Commerce Relevance Learning},
year = {2025},
isbn = {9798400713316},
publisher = {Association for Computing Machinery},
address = {New York, NY, USA},
url = {https://doi.org/10.1145/3701716.3715222},
doi = {10.1145/3701716.3715222},
booktitle = {Companion Proceedings of the ACM on Web Conference 2025},
pages = {631–640},
numpages = {10},
location = {Sydney NSW, Australia},
series = {WWW '25}
}

@inproceedings{agrawal2025rationale,
    title = "Rationale-Guided Distillation for {E}-Commerce Relevance Classification: Bridging Large Language Models and Lightweight Cross-Encoders",
    author = "Agrawal, Sanjay  and
      Ahemad, Faizan  and
      Sembium, Vivek Varadarajan",
    editor = "Rambow, Owen  and
      Wanner, Leo  and
      Apidianaki, Marianna  and
      Al-Khalifa, Hend  and
      Eugenio, Barbara Di  and
      Schockaert, Steven  and
      Darwish, Kareem  and
      Agarwal, Apoorv",
    booktitle = "Proceedings of the 31st International Conference on Computational Linguistics: Industry Track",
    month = jan,
    year = "2025",
    address = "Abu Dhabi, UAE",
    publisher = "Association for Computational Linguistics",
    url = "https://aclanthology.org/2025.coling-industry.12/",
    pages = "136--148"
}

@inproceedings{
setlur2025rewarding,
title={Rewarding Progress: Scaling Automated Process Verifiers for {LLM} Reasoning},
author={Amrith Setlur and Chirag Nagpal and Adam Fisch and Xinyang Geng and Jacob Eisenstein and Rishabh Agarwal and Alekh Agarwal and Jonathan Berant and Aviral Kumar},
booktitle={The Thirteenth International Conference on Learning Representations},
year={2025},
url={https://openreview.net/forum?id=A6Y7AqlzLW}
}

@InProceedings{yuan2025free,
  title = 	 {Free Process Rewards without Process Labels},
  author =       {Yuan, Lifan and Li, Wendi and Chen, Huayu and Cui, Ganqu and Ding, Ning and Zhang, Kaiyan and Zhou, Bowen and Liu, Zhiyuan and Peng, Hao},
  booktitle = 	 {Proceedings of the 42nd International Conference on Machine Learning},
  pages = 	 {73511--73525},
  year = 	 {2025},
  editor = 	 {Singh, Aarti and Fazel, Maryam and Hsu, Daniel and Lacoste-Julien, Simon and Berkenkamp, Felix and Maharaj, Tegan and Wagstaff, Kiri and Zhu, Jerry},
  volume = 	 {267},
  series = 	 {Proceedings of Machine Learning Research},
  month = 	 {13--19 Jul},
  publisher =    {PMLR},
  url = 	 {https://proceedings.mlr.press/v267/yuan25c.html}
}

@inproceedings{
feng2025groupingroup,
title={Group-in-Group Policy Optimization for {LLM} Agent Training},
author={Lang Feng and Zhenghai Xue and Tingcong Liu and Bo An},
booktitle={The Thirty-ninth Annual Conference on Neural Information Processing Systems},
year={2025},
url={https://openreview.net/forum?id=QXEhBMNrCW}
}

@inproceedings{
yoon2025confpo,
title={Conf{PO}: Exploiting Policy Model Confidence for Critical Token Selection in Preference Optimization},
author={Hee Suk Yoon and Eunseop Yoon and Mark A. Hasegawa-Johnson and Sungwoong Kim and Chang D. Yoo},
booktitle={Forty-second International Conference on Machine Learning},
year={2025},
url={https://openreview.net/forum?id=ZG7bkp6ScT}
}

@inproceedings{
lin2025critical,
title={Critical Tokens Matter: Token-Level Contrastive Estimation Enhances {LLM}{\textquoteright}s Reasoning Capability},
author={Zicheng Lin and Tian Liang and Jiahao Xu and Qiuzhi Liu and Xing Wang and Ruilin Luo and Chufan Shi and Siheng Li and Yujiu Yang and Zhaopeng Tu},
booktitle={Forty-second International Conference on Machine Learning},
year={2025},
url={https://openreview.net/forum?id=fnz1g18EdI}
}

@inproceedings{xu2026learning,
author = {Xu, Tingqiao and Yao, Shaowei and Dong, Chenhe and Jin, Yiming and Huang, Zerui and Ou, Dan and Tang, Haihong and Zheng, Bo},
title = {Learning to Trust: Dynamic Utilization of Retrieval-Augmented Generation for E-commerce Search Relevance},
year = {2026},
isbn = {9798400725999},
publisher = {Association for Computing Machinery},
address = {New York, NY, USA},
url = {https://doi.org/10.1145/3805712.3808439},
doi = {10.1145/3805712.3808439},
booktitle = {Proceedings of the 49th International ACM SIGIR Conference on Research and Development in Information Retrieval},
pages = {5004–5008},
numpages = {5},
location = {Australia},
series = {SIGIR '26}
}

@inproceedings{
liu2025understanding,
title={Understanding R1-Zero-Like Training: A Critical Perspective},
author={Zichen Liu and Changyu Chen and Wenjun Li and Penghui Qi and Tianyu Pang and Chao Du and Wee Sun Lee and Min Lin},
booktitle={Second Conference on Language Modeling},
year={2025},
url={https://openreview.net/forum?id=5PAF7PAY2Y}
}

\newpage
\appendix

\section{Training and Evaluation Details}
\label{sec:training-details}

\subsection{Structured SFT Configuration}
\label{app:optimization-details}

Token-level SFT, Sequence-level SFT, and CB-SFT use the same verified trajectories and training settings (Table~\ref{tab:training-settings}), differing in loss aggregation.

\begin{table}[tbp]
\centering
\small
\setlength{\tabcolsep}{3pt}
\renewcommand{\arraystretch}{1.05}
\begin{tabular*}{\linewidth}{@{\extracolsep{\fill}}lr@{}}
\toprule
\textbf{Setting} & \textbf{Value} \\
\midrule
Training trajectories & 150,000 \\
Epochs & 1 \\
Effective batch size & 64 \\
Learning rate & $2\times10^{-5}$ \\
Learning rate schedule & Cosine \\
Warmup fraction & 0.05 \\
Maximum sequence length & 6,200 \\
LoRA rank / $\alpha$ & 64 / 128 \\
LoRA dropout & 0 \\
Precision & BF16 \\
\bottomrule
\end{tabular*}
\caption{Structured SFT configuration. Sequence length is measured
in tokens; batch size counts trajectories.}
\label{tab:training-settings}
\end{table}

\subsection{Offline RL Data Selection}
\label{app:rl-data-selection}

After excluding QIs used for SFT and removing duplicates, we sample six trajectories per candidate using a frozen CB-SFT checkpoint with temperature 0.7 and top-$p$ 0.95. A candidate is eligible if at least four trajectories satisfy the output protocol and the valid trajectories include both correct and incorrect predictions.

Within each gold-label class, candidates are ranked by the number of varying correctness signals among $P$, $H$, and $M$, then by the number of valid trajectories, and finally by the closeness of prediction accuracy over valid trajectories to 0.5. Mid correctness is considered only for valid trajectories that reach Mid when the gold label is 0 or 1. Ties are broken randomly. We retain 10K QIs per class and shuffle the resulting 30K set. This fixed set is shared across RL comparisons; screening trajectories are not used as SFT targets.

\subsection{Rewards and Reference Policy}
\label{app:reward-details}

Table~\ref{tab:rl-training-settings} lists the RL optimization settings. Outcome GRPO combines prediction correctness with format validity weighted by $\lambda_F$ and broadcasts one response advantage to its trainable tokens. StepGRPO and CB-GRPO both use component-level correctness signals.

Each RL run uses a frozen copy of its SFT initialization as the reference policy. The KL penalty is separate from the task reward and is not reweighted by CBO.

\textbf{CB-GRPO validity and normalization.}
Prediction and High rewards enter group normalization only when their generated spans are present and token assignment to semantic units succeeds. Mid additionally follows the eligibility conditions in Section~\ref{sec:cb-rl}. We use population standard deviation with $\epsilon=10^{-6}$. A trajectory that passes protocol checks but fails this token assignment is excluded from all component normalizations and receives zero policy advantage.

For incomplete trajectories, each of $S$, $R$, and $D$ averages over its nonempty generated stage spans. An absent semantic unit contributes zero; its structural budget is not redistributed.

\begin{table}[tbp]
\centering
\small
\setlength{\tabcolsep}{3pt}
\renewcommand{\arraystretch}{1.05}
\begin{tabular*}{\linewidth}{@{\extracolsep{\fill}}lr@{}}
\toprule
\textbf{Setting} & \textbf{Value} \\
\midrule
Training QIs & 30,000 \\
QIs per rollout batch & 128 \\
Responses per QI & 6 \\
Policy minibatch size & 384 responses \\
Learning rate & $5\times10^{-7}$ \\
Maximum prompt / response length & 3,500 / 900 \\
Rollout temperature / top-$p$ & 0.7 / 0.95 \\
Policy clip range & $[0.8,1.2]$ \\
KL coefficient $\beta$ & 0.001 \\
Format coefficient $\lambda_F$ & 0.1 \\
Entropy regularization coefficient & 0 \\
\bottomrule
\end{tabular*}
\caption{Structured RL configuration. Lengths are measured in tokens; policy minibatch size is global across GPUs.}
\label{tab:rl-training-settings}
\end{table}

\subsection{Dynamic Sampling}
\label{app:dynamic-sampling}

We use the active-group criterion in Section~\ref{sec:cb-rl}, based on valid reward variation in $P$, $H$, or $M$, excluding $F$. The sampler considers at most three candidate batches, including the initial batch, to select 128 QI groups.

Selection uses gold labels, not sampled predictions. The per-label quotas rotate as 43, 43, and 42 across batches. Within each label, active groups are prioritized by the number of varying reward components; inactive groups fill any shortfall. Each selected group retains all six responses. Additional candidate batches increase rollout generation, so equal training steps do not imply equal generation cost.

\subsection{Evaluation Protocol}
\label{app:evaluation-details}

All RL results are reported at step 234, corresponding to the nominal one-epoch budget on the 30K RL set (Table~\ref{tab:rl-training-settings}). Overall metrics are computed from predictions pooled across the three subsets, rather than by averaging subset scores.

\section{Trajectory Statistics}
\label{sec:trajectory-statistics}

\textbf{Token counts.}
We count supervised tokens in all 150,000 SFT trajectories using the training tokenizer and SFT parser. Prompts, padding, and returned rule texts are excluded. Table~\ref{tab:semantic-token-counts} reports each unit's token count and its share of all supervised tokens in the dataset.

\begin{table}[tbp]
\centering
\small
\setlength{\tabcolsep}{3pt}
\begin{tabular*}{\linewidth}{@{\extracolsep{\fill}}lrr@{}}
\toprule
\textbf{Semantic unit} & \textbf{Tokens} & \textbf{Share (\%)} \\
\midrule
Prediction ($P$) & 150,000 & 0.68 \\
Selection ($S$) & 1,031,186 & 4.68 \\
Rationale ($R$) & 15,836,815 & 71.90 \\
Decision ($D$) & 324,044 & 1.47 \\
Format ($F$) & 4,682,988 & 21.26 \\
\midrule
Total & 22,025,033 & 100.00 \\
\bottomrule
\end{tabular*}
\caption{Supervised-token counts and shares across semantic units in the 150K SFT trajectories.}
\label{tab:semantic-token-counts}
\end{table}

\textbf{Token assignment.}
Token categories follow the response structure in
Figure~\ref{fig:prompt-structured-training}. Prediction values belong to $P$ and selection contents to $S$. Within each High/Mid block, decision values belong to $D$ and the remaining content belongs to $R$. Counts for $S$, $R$, and $D$ combine the High and optional Mid stages. The remaining tags, separators, and end-of-turn suffix belong to $F$.

\begin{table}[tbp]
\centering
\small
\setlength{\tabcolsep}{3pt}
\begin{tabular*}{\linewidth}{@{\extracolsep{\fill}}lrrrr@{}}
\toprule
\textbf{Path} & \textbf{Count} & \textbf{Mean} & \textbf{Median} & \textbf{P95} \\
\midrule
High only & 62,978 & 95.6 & 94 & 121 \\
High and Mid & 87,022 & 183.9 & 181 & 231 \\
\midrule
All trajectories & 150,000 & 146.8 & 156 & 221 \\
\bottomrule
\end{tabular*}
\caption{Supervised-token lengths by decision path. Returned rule texts are excluded. P95 denotes the 95th percentile.}
\label{tab:trajectory-lengths}
\end{table}

Trajectories that reach Mid contain 1.92 times as many supervised tokens on average as those that stop at High (Table~\ref{tab:trajectory-lengths}). Rationale tokens outnumber prediction tokens by approximately 105.6 to one. These token counts do not measure gradient contributions.

\section{Additional Ablation Results}
\label{sec:additional-ablations}

\subsection{CBO Components Across Training Stages}
\label{sec:cbo-component-stages}

Table~\ref{tab:cbo-component-stages} separates the SFT and RL results of the component ablations in Table~\ref{tab:ablation}(a). Each variant is applied in both stages, with RL initialized from its corresponding SFT checkpoint. The training QIs and RL reward definitions are fixed, and dynamic sampling is disabled.

Without equal unit weighting, performance is lower after SFT and decreases further during RL. Without active stage averaging, SFT performance is similar to full CBO, but performance after RL is lower.

\begin{table}[tbp]
\centering
\small
\setlength{\tabcolsep}{2pt}
\renewcommand{\arraystretch}{1.08}
\begin{tabular*}{\linewidth}{@{\extracolsep{\fill}}p{0.43\linewidth}rr@{}}
\toprule
\textbf{Variant} & \textbf{After SFT} & \textbf{After RL} \\
\midrule
w/o active stage averaging
& \textbf{81.58 / 79.35} & 84.74 / 82.48 \\
w/o equal unit weighting
& 78.04 / 74.83 & 73.31 / 61.61 \\
Full CBO & 81.48 / 79.22 & \textbf{85.27 / 83.09} \\
\bottomrule
\end{tabular*}
\caption{CBO component ablations after SFT and RL. Scores are Overall ACC / Macro-F1 (\%). Each variant uses its corresponding SFT checkpoint for RL, with dynamic sampling disabled. Best scores in each column are bold.}
\label{tab:cbo-component-stages}
\end{table}

\subsection{SFT Initialization}
\label{sec:sft-init-ablation}

We compare Token-level SFT and CB-SFT initializations trained on the same 150K trajectories. Each initialization is followed by StepGRPO and CB-GRPO using the same 30K RL QIs, with dynamic sampling disabled. Table~\ref{tab:sft-init-ablation} shows that both RL objectives improve ACC and Macro-F1 from CB-SFT but reduce both metrics from Token-level SFT. The decline occurs with both RL objectives, rather than only CB-GRPO. These results highlight the importance of SFT initialization for subsequent RL under the tested training configuration.

\begin{table}[tbp]
\centering
\small
\setlength{\tabcolsep}{3pt}
\renewcommand{\arraystretch}{1.05}
\begin{tabular*}{\linewidth}{@{\extracolsep{\fill}}lrr@{}}
\toprule
\textbf{Training stage} & \textbf{ACC} & \textbf{Macro-F1} \\
\midrule
\rowcolor[gray]{0.96}
\multicolumn{3}{l}{\textbf{Token-level SFT initialization}} \\
After SFT & \textbf{77.50} & \textbf{74.76} \\
+ StepGRPO & 74.45 & 64.97 \\
+ CB-GRPO & 71.70 & 57.25 \\
\midrule
\rowcolor[gray]{0.96}
\multicolumn{3}{l}{\textbf{CB-SFT initialization}} \\
After SFT & 81.48 & 79.22 \\
+ StepGRPO & 84.59 & 82.24 \\
+ CB-GRPO & \textbf{85.27} & \textbf{83.09} \\
\bottomrule
\end{tabular*}
\caption{Effect of SFT initialization on subsequent RL. Scores are Overall ACC and Macro-F1 (\%). Dynamic sampling is disabled. Best scores within each initialization group are bold.}
\label{tab:sft-init-ablation}
\end{table}

\subsection{RL Objective Variants}
\label{sec:rl-aggregation-ablation}

We compare RL objective variants with the same CB-SFT initialization and RL QIs, with dynamic sampling disabled (Table~\ref{tab:rl-aggregation-ablation}). The variants differ in aggregation, advantage assignment, and validity handling. Sequence-level aggregation performs slightly below token-level aggregation, by 0.22 ACC and 0.23 Macro-F1 points. CB-GRPO improves over token-level StepGRPO by 0.68 ACC and 0.85 Macro-F1 points.

\begin{table}[tbp]
\centering
\small
\setlength{\tabcolsep}{3pt}
\renewcommand{\arraystretch}{1.05}
\begin{tabular*}{\linewidth}{@{\extracolsep{\fill}}p{0.60\linewidth}rr@{}}
\toprule
\textbf{Objective variant}
& \textbf{ACC} & \textbf{Macro-F1} \\
\midrule
Token-level (StepGRPO) & 84.59 & 82.24 \\
Sequence-level (StepGRPO) & 84.37 & 82.01 \\
Cascade-balanced (CB-GRPO) & \textbf{85.27} & \textbf{83.09} \\
\bottomrule
\end{tabular*}
\caption{RL objective variants with a shared CB-SFT initialization. Scores are Overall ACC and Macro-F1 (\%). Dynamic sampling is disabled. Best scores are bold.}
\label{tab:rl-aggregation-ablation}
\end{table}

\subsection{Rule Interaction Ablation Protocol}
\label{app:rule-ablation-protocol}

We regenerate rationales from the QI input and general relevance guidelines, conditioned on the original label and fixed High/Mid decisions. The generator receives neither the original rationales nor the rule library. It produces a High rationale for every trajectory and a Mid rationale only when the fixed path reaches Mid; labels and decisions remain unchanged. With selection removed, CBO assigns equal weight to $\{P,R,D,F\}$ and retains active stage averaging for $R$ and $D$.

\section{Case Studies}
\label{app:case-studies}

Figures~\ref{fig:case-element} and~\ref{fig:case-apparel} show QIs misclassified by Label-only SFT but correctly classified by CB-GRPO. The full interactions are regenerated with greedy decoding from the final checkpoint. Text is translated and abridged, and omitted inputs use placeholders; brand names, protocol tags, and rule IDs are retained. Gold and baseline predictions are shown for comparison, not as model inputs.

In these cases and the templates below,
\texttt{\{relevance\_guidelines\}} denotes general criteria for judging relevance from category, brand, and query-specified attributes. The \texttt{\{rule\_index\}} lists Rule IDs and brief descriptions; full rule texts are returned after selection. Query and item feature placeholders denote serialized text features, such as query understanding outputs and item brand and category information.

\begingroup
\newcommand{\caseout}[1]{{\ttfamily #1\par}}
\newcommand{\caseenv}[1]{{#1\par}}
\newcommand{\casefield}[2]{#1 #2\par}
\newcommand{\casereason}[1]{\texttt{reason:} #1\par}
\newcommand{\caseheading}[1]{\par\noindent\textbf{#1}\par}

\begin{figure}[tp]
\centering
\begin{cbodisplaybox}{Case 1: Matching a Bear-Themed Query}
Gold: 2\hfill Label-only SFT: 0\hfill CB-GRPO: 2\par
\caseheading{Input Prompt}
\casefield{Instructions:}{Predict relevance first, then select rules
and make High and, if needed, Mid decisions.}
\casefield{Relevance guidelines:}{\texttt{\{relevance\_guidelines\}}}
\casefield{Rule index:}{\texttt{\{rule\_index\}}}
\casefield{Query:}{bear}
\casefield{Query features:}{Extracted term: bear;
\texttt{\{other\_query\_features\}}}
\casefield{Item title:}{Disney Duffy plush toy}
\casefield{Item features:}{Brand: Disney; category: Plush toys;
\texttt{\{other\_item\_features\}}}
\tcblower
\caseheading{CB-GRPO Interaction}
\caseout{<FINAL>2</FINAL>}
\caseout{<SELECT\_HIGH>\allowbreak CAT\_\allowbreak MULTI\_\allowbreak INTENT,\allowbreak ELEMENT\_\allowbreak TERM\allowbreak </SELECT\_HIGH>}
\caseenv{\texttt{<RULE\_EVIDENCE stage="HIGH">}\par
\texttt{[HIGH:CAT\_\allowbreak MULTI\_\allowbreak INTENT]}\par
A query may have several common product interpretations. An item matching one genuine interpretation can receive label 2; merely sharing the query word is insufficient. 
[...]\par
\texttt{[HIGH:ELEMENT\_\allowbreak TERM]}\par
When the query specifies a motif or character rather than a product category or brand, items genuinely featuring it can receive label 2 across categories; items without it receive label 0. For example, ``little bear'' can match bear-patterned clothing or bear-shaped toys.\par
\texttt{</RULE\_EVIDENCE>}}
\caseout{<HIGH>}
\casereason{The query ``bear'' expresses a motif or character without specifying a product category. Under ELEMENT\_TERM, the Disney Duffy plush toy matches this bear-themed intent. It therefore satisfies a genuine interpretation of the query and meets the criteria for label 2.}
\caseout{decision: HIGH}
\caseout{</HIGH>}
\end{cbodisplaybox}
\captionsetup{position=bottom}
\caption{Matching a bear-themed query to a plush toy. The model predicts 2 and subsequently selects rules supporting a High decision; no Mid stage is executed. Rule evidence is returned by the environment.}
\label{fig:case-element}
\end{figure}

\begin{figure}[tp]
\centering
\begin{cbodisplaybox}{Case 2: Similar Clothing Categories}
Gold: 1\hfill Label-only SFT: 2\hfill CB-GRPO: 1\par
\caseheading{Input Prompt}
\casefield{Instructions:}{Predict relevance first, then select rules
and make High and, if needed, Mid decisions.}
\casefield{Relevance guidelines:}{\texttt{\{relevance\_guidelines\}}}
\casefield{Rule index:}{\texttt{\{rule\_index\}}}
\casefield{Query:}{``Crocodile'' short-sleeved T-shirt}
\casefield{Query features:}{Predicted brand: LACOSTE;
\texttt{\{other\_query\_features\}}}
\casefield{Item title:}{LACOSTE men's short-sleeved polo shirt with a
contrasting logo}
\casefield{Item features:}{Brand: LACOSTE; category: Polo shirts; \texttt{\{other\_item\_features\}}}
\tcblower
\caseheading{CB-GRPO Interaction}
\caseout{<FINAL>1</FINAL>}
\caseout{<SELECT\_HIGH>\allowbreak CAT\_\allowbreak APPAREL\_\allowbreak MATRIX\allowbreak </SELECT\_HIGH>}
\caseenv{\texttt{<RULE\_EVIDENCE stage="HIGH">}\par
\texttt{[HIGH:CAT\_\allowbreak APPAREL\_\allowbreak MATRIX]}\par
Compare garment form and primary use, not just the broad apparel category. Similar pairs such as down jackets and padded coats may receive 1; outer trousers versus underwear or base-layer trousers generally receive 0. Inner/outer wear boundaries take priority. [...]\par
\texttt{</RULE\_EVIDENCE>}}
\caseout{<HIGH>}
\casereason{The query explicitly requests a short-sleeved T-shirt,
whereas the item is a short-sleeved polo shirt. Under CAT\_\allowbreak APPAREL\_\allowbreak MATRIX, both are short-sleeved tops worn as outer garments, but their garment forms and category definitions differ, so they are not fully equivalent and cannot completely meet the criteria for level 2.}
\caseout{decision: NON\_HIGH}
\caseout{</HIGH>}
\caseout{<SELECT\_MID>\allowbreak CAT\_\allowbreak APPAREL\_\allowbreak MATRIX\allowbreak </SELECT\_MID>}
\caseenv{\texttt{<RULE\_EVIDENCE stage="MID">}\par
\texttt{NO\_NEW\_EVIDENCE}\par
\texttt{</RULE\_EVIDENCE>}}
\caseout{<MID>}
\casereason{The query requests a short-sleeved T-shirt, while the
item is a short-sleeved polo shirt. Under CAT\_\allowbreak APPAREL\_\allowbreak MATRIX, both are similar categories of tops worn as outer garments; the brand (LACOSTE) and short-sleeved style match, partially satisfying the core intent and meeting the criteria for level 1.}
\caseout{decision: MID}
\caseout{</MID>}
\end{cbodisplaybox}
\captionsetup{position=bottom}
\caption{Similar clothing categories. The model predicts 1, followed
by Non-High and Mid decisions. The Mid stage reuses the High rule;
\texttt{NO\_NEW\_EVIDENCE} indicates that its text is not inserted again.}
\label{fig:case-apparel}
\end{figure}
\endgroup

\section{Prompt Templates}
\label{app:prompt-templates}

Figures~\ref{fig:prompt-generation} and~\ref{fig:prompt-structured-training} show abridged English translations of the Chinese prompts for data synthesis and relevance modeling, respectively. Input placeholders follow Appendix~\ref{app:case-studies}.

\begingroup
\newcommand{\cbosharedinput}{%
\begin{cbodisplaybox}{Shared Input}
\begin{tabularx}{\linewidth}{@{}>{\raggedright\arraybackslash}X>{\raggedright\arraybackslash}X@{}}
Relevance guidelines: \texttt{\{relevance\_guidelines\}} &
Rule index: \texttt{\{rule\_index\}} \\
Query: \texttt{\{query\}} & Item title: \texttt{\{item\_title\}} \\
Query features: \texttt{\{query\_features\}} &
Item features: \texttt{\{item\_features\}}
\end{tabularx}
\end{cbodisplaybox}}

\begin{figure*}[tp]
\centering
\cbosharedinput
\begin{tcbraster}[
  raster columns=2,
  raster equal height=rows,
  raster valign=top,
  raster column skip=0.03\textwidth,
  raster after skip=0pt,
  valign=top
]
\begin{cbodisplaybox}{Trajectory Generation: Call Instructions}
You are an e-commerce search relevance analyst. Follow the guidelines and ground judgments in the supplied input and interaction history.

\textbf{High selection.} Select up to two applicable Rule IDs,
or \texttt{NO\_RULE}. Output only the \texttt{SELECT\_HIGH} block.

\textbf{High decision.} Given the selected IDs and returned rule texts, output only the \texttt{HIGH} block, containing a brief \texttt{reason:} and a \texttt{decision: HIGH/NON\_HIGH}.
Do not generate or rewrite rule texts.

\textbf{Mid calls.} Only after \texttt{NON\_HIGH}, repeat selection and decision in separate calls using \texttt{SELECT\_MID} and \texttt{MID}, with \texttt{decision: MID/LOW}. Previously returned rules remain available in the history.
\end{cbodisplaybox}
\begin{cbodisplaybox}{Trajectory Verification: Instructions}
You are an independent relevance auditor. Review the shared input and \texttt{\{trajectory\}}, including returned rule texts. Do not rewrite the trajectory.

\textbf{Check support.} Check rule applicability, support for the rationale and decisions, and consistency between the derived label and decision path. Selecting no rule is allowed.

\textbf{Return a verdict.} Return JSON containing a verdict (\texttt{supported}, \texttt{uncertain}, or \texttt{contradicted}), the supported label, rule-selection and rule-application checks, a path-consistency check, and a brief reason. Use \texttt{uncertain} when the evidence is insufficient.
\end{cbodisplaybox}
\end{tcbraster}
\captionsetup{position=bottom}
\caption{Abridged data synthesis prompts. At each active stage, one generator call selects rule IDs; the environment returns their texts before a separate call generates the rationale and decision. Each call uses the shared input and available history. Neither LLM receives the gold label; rejection sampling and deterministic checks are applied separately.}

\label{fig:prompt-generation}
\end{figure*}

\begin{figure*}[tp]
\centering
\cbosharedinput
\begin{cbodisplaybox}{Relevance Model: Instructions and Response Structure}
\textbf{Instructions.}\par
You are an e-commerce search relevance analyst. Use the shared input.

\textbf{Prediction.} Output the relevance prediction first. Do not revise it or produce another prediction block.

\textbf{Rule interaction.} Select up to two applicable rules per stage, or \texttt{NO\_RULE}. After their texts are returned, generate a rationale and decision supported by the input and rules. Do not generate rule texts yourself. Keep decisions consistent with the prediction.
\tcblower
\textbf{Response structure.}\par
\texttt{<FINAL>\{prediction\}</FINAL>}\par
\texttt{<SELECT\_HIGH>\{rule\_ids\}</SELECT\_HIGH>}\par
Environment return (not model output):\par
\texttt{<RULE\_EVIDENCE stage="HIGH">}\par
\texttt{\{returned\_rule\_texts\}}\par
\texttt{</RULE\_EVIDENCE>}\par
\texttt{<HIGH>}\par
\texttt{reason: \{rationale\}}\par
\texttt{decision: HIGH/NON\_HIGH}\par
\texttt{</HIGH>}\par
Only after \texttt{NON\_HIGH}, repeat with \texttt{SELECT\_MID}, \texttt{RULE\_EVIDENCE stage="MID"}, \texttt{MID}, and decisions
\texttt{MID}/\texttt{LOW}. Previously returned texts are not repeated;
\texttt{NO\_NEW\_EVIDENCE} indicates that no new text is inserted.
\end{cbodisplaybox}
\captionsetup{position=bottom}
\caption{Abridged relevance-model prompt and interaction format. SFT uses verified prediction-first targets; RL samples the prediction and subsequent interaction. Evaluation stops after the prediction block. The content of \texttt{FINAL} belongs to $P$; its delimiters belong to $F$.}
\label{fig:prompt-structured-training}
\end{figure*}
\endgroup

\end{document}